\documentclass[11pt,a4paper]{article}
\usepackage[T1]{fontenc}
\usepackage{lmodern}
\usepackage[hmargin=24mm,vmargin=24mm]{geometry}
\usepackage{amsmath,amssymb,amsthm}
\usepackage{booktabs,array}
\usepackage{enumitem}
\usepackage{xcolor}
\usepackage{tikz}
\usetikzlibrary{arrows.meta,calc,positioning}
\usepackage[font=small,labelfont=bf]{caption}
\usepackage{placeins}

\usepackage[hidelinks]{hyperref}
\hypersetup{pdftitle={Three Clocks Suffice for Undecidability of Timed Automata with Additive Constraints},
  pdfauthor={Krishna Shankaranarayanan, Durgam Latha, Dion Reji}}

\definecolor{ink}{HTML}{2E3A44}
\definecolor{xcol}{HTML}{1F5FAD}      
\definecolor{ycol}{HTML}{CC5A00}      
\definecolor{zcol}{HTML}{6F6F6F}      
\definecolor{initcol}{HTML}{55636F}   
\definecolor{tileA}{HTML}{0B7A68}     
\definecolor{tileB}{HTML}{7A3E9D}     
\definecolor{framecol}{HTML}{A87900}  
\definecolor{checkcol}{HTML}{2C8A3C}  

\tikzset{
  >={Stealth[length=2mm]},
  loc/.style={circle,draw=ink,fill=white,minimum size=6.5mm,inner sep=0pt,font=\small},
  sloc/.style={circle,draw=ink,fill=white,minimum size=3.4mm,inner sep=0pt},
  gloc/.style={rounded corners=2pt,draw=ink,fill=white,inner sep=2.5pt,font=\scriptsize},
  edge/.style={->,draw=ink,line width=.6pt},
  xedge/.style={->,draw=xcol,line width=.9pt},
  yedge/.style={->,draw=ycol,line width=.9pt},
  tickedge/.style={->,draw=zcol,line width=.9pt},
  lab/.style={font=\scriptsize,inner sep=1.5pt},
  gadget/.style={rounded corners=5pt,line width=.9pt},
  trace/.style={line width=1.1pt},
  drop/.style={densely dashed,line width=.55pt},
  remain/.style={draw=zcol,dashed,line width=.7pt},
}

\newcommand{\wrap}{\mathsf{wrap}}
\newcommand{\meet}{\mathsf{meet}}
\newcommand{\hold}{\mathsf{hold}}
\newcommand{\app}{\mathsf{app}}
\newcommand{\ev}{\mathrm{ev}}
\newcommand{\str}[1]{\mathtt{#1}}
\newcommand{\tw}[1]{\textcolor{xcol}{\mathtt{#1}}}
\newcommand{\bw}[1]{\textcolor{ycol}{\mathtt{#1}}}
\newcommand{\tA}{\textcolor{tileA}{A}}
\newcommand{\tB}{\textcolor{tileB}{B}}
\newcommand{\qe}{q_{\emptyset}}
\newcommand{\qp}{q_{+}}
\newcommand{\gInit}{\textup{\textsc{Init}}}
\newcommand{\gCheck}{\textup{\textsc{Check}}}
\newcommand{\gFrame}{\textup{\textsc{Frame}}}
\newcommand{\gTile}{\textup{\textsc{Tile}}}
\newcommand{\Aut}{\mathcal{A}}

\newtheorem{theorem}{Theorem}
\newtheorem{lemma}{Lemma}
\newtheorem{corollary}{Corollary}
\theoremstyle{definition}
\newtheorem{definition}{Definition}
\newtheorem{example}{Example}
\theoremstyle{remark}

\title{Three Clocks Suffice for Undecidability of\\ Timed Automata with Additive Constraints}
\author{Shankaranarayanan Krishna \qquad Durgam Latha \qquad Dion Reji\\[4pt]
  \normalsize {\it Indian Institute of Technology Bombay, Mumbai, India}}
\date{}

\begin{document}
\maketitle

\begin{abstract}
B\'erard and Dufourd studied timed automata whose guards may compare
the sum of two clocks with a constant. They showed that emptiness is
decidable with two clocks and undecidable with four, and left the case
of three clocks open. We show that three clocks suffice for
undecidability, by a reduction from the Post correspondence problem. 
\end{abstract}

\section{Introduction}

A timed automaton~\cite{AD} is a finite automaton equipped with
real-valued clocks. All clocks start at zero and increase at the same
rate as time. A transition may require the current clock values to
satisfy a \emph{guard}, and it may reset some clocks to zero. In the
classical model a guard compares a clock with an integer; common
extensions also allow the difference of two clocks. Because all clocks advance together, the
difference of two clocks does not change while time passes. This is one
reason why finitely many \emph{regions} of clock values suffice to
decide whether an automaton has an accepting run~\cite{AD}.

This paper is about guards that compare the \emph{sum} of two clocks
with a constant, such as \(z+x=1\). A sum of two clocks increases at
rate two, so such a guard behaves quite differently. It helps to read
it as \(x=1-z\): it holds at the moment when \(x\) equals the time that
remains until \(z\) reaches \(1\). B\'erard and Dufourd~\cite{BD}
considered guards built from the atoms
\[
  c\bowtie n,\qquad c-d\bowtie n,\qquad c+d\bowtie n
  \qquad(c,d\text{ clocks},\ n\in\mathbb N,\
  {\bowtie}\in\{<,=,>\}).
\]
They proved that emptiness is decidable for automata with two
clocks~\cite[Proposition~1]{BD}, even though additive constraints make
the model strictly more expressive than classical timed
automata~\cite{BD}. They also proved that emptiness is undecidable for four clocks,
using only atoms \(c\bowtie n\) and sums equal to
\(1\)~\cite[Theorem~2]{BD}. Their proof simulates a two-counter machine.
One clock marks unit intervals, a counter value \(n\) is represented by
\(n\) events inside one interval, placed by successive halvings, and
three further clocks exchange roles from one interval to the next. For
three clocks they wrote that the problem remains open, adding that it
seemed difficult to simulate more than one counter~\cite[Section~4]{BD}.
Manasa, Krishna and Nagaraj~\cite[Theorem~4]{MKN} later proved
undecidability with three clocks in a richer model that also allows
updates such as \(x:=d-y\). Such an update writes a value into a clock,
which a reset to zero cannot do, so their result leaves the original
question open. This paper settles it.

\begin{theorem}\label{thm:main}
Emptiness is undecidable for timed automata with three clocks and
additive clock constraints. This holds already for automata over a
one-letter alphabet whose updates are resets to zero and whose guards
are conjunctions of the five atoms
\[
  x=1,\qquad y=1,\qquad z=1,\qquad z+x=1,\qquad z+y=1 .
\]
\end{theorem}

Since emptiness is decidable with two clocks, three is the exact
threshold (Corollary~\ref{cor:threshold}).

\begin{figure}[t]
\centering
\begin{tikzpicture}[x=2.28cm,y=1cm,font=\small]
  \foreach \t in {1,...,5}
    \draw[zcol!45,densely dotted] (\t,-0.3) -- (\t,4.2);
  \begin{scope}[yshift=4.3cm]
    \draw[gadget,draw=initcol,fill=initcol!12] (0.03,0) rectangle (0.97,1.22);
    \node[font=\scriptsize\bfseries,text=initcol] at (0.5,0.95) {\gInit};
    \node[font=\scriptsize] at (0.5,0.42) {\(x\!=\!y\!=\!\tfrac12\)};
    \draw[gadget,draw=tileA,fill=tileA!8] (1.03,0) rectangle (2.97,1.22);
    \node[font=\scriptsize\bfseries,text=tileA] at (2,1.0) {\gTile\((\tA)\)};
    \draw[gadget,draw=tileB,fill=tileB!8] (3.03,0) rectangle (4.97,1.22);
    \node[font=\scriptsize\bfseries,text=tileB] at (4,1.0) {\gTile\((\tB)\)};
    \draw[gadget,draw=checkcol,fill=checkcol!12] (5.03,0) rectangle (5.72,1.22);
    \node[font=\scriptsize\bfseries,text=checkcol] at (5.375,0.95) {\gCheck};
    \node[font=\scriptsize] at (5.375,0.42) {\(x\!=\!y\!=\!1\)};
    \foreach \a/\P/\Q in {1/\app_0/\app_0,2/\hold/\app_1,3/\app_1/\app_0,4/\app_0/\hold}{
      \draw[rounded corners=2pt,draw=framecol,fill=framecol!12,line width=.5pt]
        (\a+0.07,0.08) rectangle (\a+0.93,0.78);
      \node[font=\scriptsize,text=xcol] at (\a+0.5,0.58) {\(x\colon \P\)};
      \node[font=\scriptsize,text=ycol] at (\a+0.5,0.28) {\(y\colon \Q\)};
    }
  \end{scope}
  \begin{scope}[yshift=2.85cm,y=0.95cm]
    \draw[gray!40] (0,0) -- (5.78,0);
    \node[anchor=east,text=zcol] at (-0.04,0.5) {\(z\)};
    \draw[zcol,trace] (0,0)--(1,1) (1,0)--(2,1) (2,0)--(3,1) (3,0)--(4,1)
      (4,0)--(5,1) (5,0)--(5.6875,0.6875);
    \draw[zcol,drop] (1,1)--(1,0) (2,1)--(2,0) (3,1)--(3,0) (4,1)--(4,0) (5,1)--(5,0);
  \end{scope}
  \begin{scope}[yshift=1.5cm,y=0.95cm]
    \draw[gray!40] (0,0) -- (5.78,0);
    \node[anchor=east,text=xcol] at (-0.04,0.5) {\(x\)};
    \draw[xcol,trace] (0,0)--(0.5,0.5) (0.5,0)--(1.5,1) (1.5,0)--(1.75,0.25)
      (1.75,0)--(2.75,1) (2.75,0)--(3.375,0.625) (3.375,0)--(4.375,1)
      (4.375,0)--(4.6875,0.3125) (4.6875,0)--(5.6875,1);
    \draw[xcol,drop] (0.5,0.5)--(0.5,0) (1.5,1)--(1.5,0) (1.75,0.25)--(1.75,0)
      (2.75,1)--(2.75,0) (3.375,0.625)--(3.375,0) (4.375,1)--(4.375,0)
      (4.6875,0.3125)--(4.6875,0);
    \foreach \t/\v in {1/.5,2/.25,3/.25,4/.625,5/.3125}
      \fill[xcol] (\t,\v) circle (1.4pt);
    \filldraw[fill=checkcol,draw=white] (5.6875,1) circle (2pt);
  \end{scope}
  \begin{scope}[yshift=0.15cm,y=0.95cm]
    \draw[gray!40] (0,0) -- (5.78,0);
    \node[anchor=east,text=ycol] at (-0.04,0.5) {\(y\)};
    \draw[ycol,trace] (0,0)--(0.5,0.5) (0.5,0)--(1.5,1) (1.5,0)--(1.75,0.25)
      (1.75,0)--(2.375,0.625) (2.375,0)--(3.375,1) (3.375,0)--(3.6875,0.3125)
      (3.6875,0)--(4.6875,1) (4.6875,0)--(5.6875,1);
    \draw[ycol,drop] (0.5,0.5)--(0.5,0) (1.5,1)--(1.5,0) (1.75,0.25)--(1.75,0)
      (2.375,0.625)--(2.375,0) (3.375,1)--(3.375,0) (3.6875,0.3125)--(3.6875,0)
      (4.6875,1)--(4.6875,0);
    \foreach \t/\v in {1/.5,2/.25,3/.625,4/.3125,5/.3125}
      \fill[ycol] (\t,\v) circle (1.4pt);
    \filldraw[fill=checkcol,draw=white] (5.6875,1) circle (2pt);
  \end{scope}
  \foreach \t in {0,...,5}
    \node[font=\scriptsize,text=zcol] at (\t,-0.12) {\(\t\)};
  \node[font=\scriptsize,text=zcol] at (5.6875,-0.12) {\(\tfrac{91}{16}\)};
  \node[anchor=east,font=\scriptsize,text=xcol] at (-0.04,-0.6) {top word};
  \node[anchor=east,font=\scriptsize,text=ycol] at (-0.04,-0.95) {bottom word};
  \node[anchor=east,font=\scriptsize,text=xcol] at (-0.04,-1.3) {\(x\) stores};
  \node[anchor=east,font=\scriptsize,text=ycol] at (-0.04,-1.65) {\(y\) stores};
  \node[anchor=east,font=\scriptsize] at (-0.04,-2.0) {location};
  \foreach \t/\U/\V/\X/\Y/\L in {
      1/\varepsilon/\varepsilon/1{/}2/1{/}2/\qe,
      2/\str0/\str0/1{/}4/1{/}4/\text{inside},
      3/\str0/\str{01}/1{/}4/5{/}8/\qp,
      4/\str{01}/\str{010}/5{/}8/5{/}16/\text{inside},
      5/\str{010}/\str{010}/5{/}16/5{/}16/\qp}{
    \node[font=\scriptsize,text=xcol] at (\t,-0.6) {\(\U\)};
    \node[font=\scriptsize,text=ycol] at (\t,-0.95) {\(\V\)};
    \node[font=\scriptsize,text=xcol] at (\t,-1.3) {\(\X\)};
    \node[font=\scriptsize,text=ycol] at (\t,-1.65) {\(\Y\)};
    \node[font=\scriptsize] at (\t,-2.0) {\(\L\)};
  }
  \node[font=\scriptsize,text=checkcol] at (5.6875,-2.0) {\(f\)};
\end{tikzpicture}
\caption{An accepting run for the running example, the instance with
tiles \(\tA=(\tw0,\bw{01})\) and \(\tB=(\tw{10},\bw0)\). The clock
\(z\) is reset at every integer time, which cuts the run into frames.
The top band shows the active gadget and, in each frame, the commands
for \(x\) and \(y\): \(\app_b\) appends the bit \(b\) and \(\hold\)
keeps the word. Solid lines are clock values and dashed drops are
resets. At each frame boundary (dots) the values of \(x\) and \(y\)
encode the top and bottom words built so far, as listed below the
plot. At time \(\frac{91}{16}\) both word clocks reach \(1\) together
(green dots), which is what \gCheck\ tests.}
\label{fig:overview}
\end{figure}
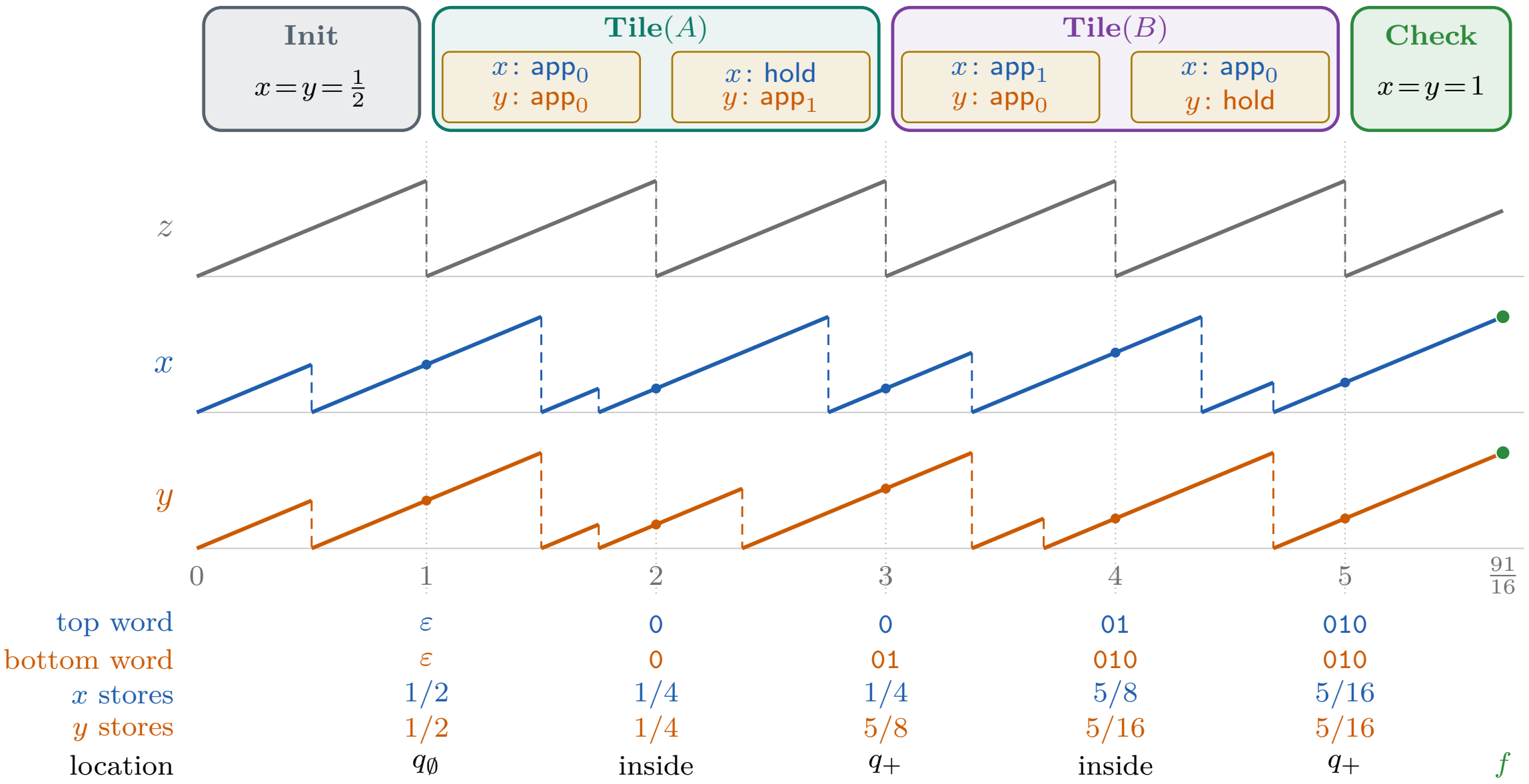

We do not simulate counters. Instead we reduce from the Post
correspondence problem (PCP). An instance is a list of \emph{tiles},
each carrying a top word and a bottom word, and the question is whether
some nonempty sequence of tiles spells the same word along the top and
along the bottom. Our automaton guesses such a sequence tile by tile.
It encodes the top concatenation as a number held by one clock and the
bottom concatenation as a number held by another, and it accepts
exactly when the two numbers are equal. Figure~\ref{fig:overview} shows
an accepting run for the instance with the two tiles
\(\tA=(\tw0,\bw{01})\) and \(\tB=(\tw{10},\bw0)\), which serves as the
running example throughout the paper (Example~\ref{ex:running}).

The run is cut into \emph{frames} of length one by the \emph{frame
clock} \(z\), which is reset exactly at the integer times. We call \(x\)
and \(y\) the \emph{word clocks}. Inside a frame their values change
continuously and need not mean anything. At every frame boundary,
however, when \(z\) has just been reset, \(x\) holds the top word built
so far and \(y\) the bottom word, each encoded as a number in
\((0,1)\). The binary expansion of this number lists the bits of the
word in reverse order, followed by an end marker \(1\)
(Section~\ref{sec:words}). During a frame each word clock either
appends one bit to its word or keeps it. A tile is a fixed sequence of
frames that appends the tile's top word to the word held by \(x\) and
its bottom word to the word held by \(y\). After a nonempty sequence of
tiles, one transition checks whether \(x\) and \(y\) hold the same
number.

The automaton is assembled from gadgets. \emph{Command gadgets} update one word clock during one
frame. A \emph{frame gadget} runs two command gadgets in the same
frame, and a \emph{tile gadget} is a chain of frame gadgets. The
\emph{initialization} and \emph{check gadgets} begin and end every
accepting run. Section~\ref{sec:ta} fixes the syntax and semantics,
Section~\ref{sec:words} the encoding of words, Section~\ref{sec:gadgets}
the gadgets, Section~\ref{sec:assembly} the automaton, and
Section~\ref{sec:proof} the proof. With the whole construction in view,
Section~\ref{sec:why} explains why three clocks suffice.
Table~\ref{tab:notation} collects the notation; every item is explained
where it first appears.

\begin{table}[t]
\centering
\caption{Notation, in order of appearance, with instances from the
running example.}
\label{tab:notation}
\small
\begin{tabular}{@{}>{\raggedright}p{2.45cm}>{\raggedright}p{6.55cm}
                >{\raggedright\arraybackslash}p{5.3cm}@{}}
\toprule
\textbf{Notation} & \textbf{Meaning} & \textbf{Example}\\
\midrule
frame, boundary & unit time interval ending with a reset of \(z\);
  the instant at which it starts & time interval \([3,4]\) in Figure~\ref{fig:overview} is the first frame of
  \(\gTile(\tB)\)\\\hline
\(u_J\), \(v_J\) & top and bottom concatenations of a sequence \(J\)
  of tiles & \(u_{\tA\tB}=v_{\tA\tB}=\str{010}\)\\\hline
\(x\), \(y\) & word clocks; at frame boundaries they hold the numbers
  that encode the top and the bottom word & at time \(3\) in Figure~\ref{fig:overview},
  \(x=\frac14\) and \(y=\frac58\)\\\hline
\(z\) & frame clock, reset exactly at the end of each frame &
  inside a frame, \(z\) is the elapsed time\\\hline
\(E(w)\) & the number in \((0,1)\) that stores the word \(w\) &
  \(E(\str{01})=\frac58\)\\\hline
\(\hold\), \(\app_b\) & \textbf{commands:} keep the stored word, append the bit
  \(b\) & \(\app_1(\frac14)=\frac58\)\\\hline
\(\wrap_c\), \(\meet_c\) & \textbf{events:} edges that reset the word
  clock \(c\), and no other clock, when \(c=1\), resp.\ when \(z+c=1\) &
  \(\wrap_y\) at time \(3+\frac38\) in Figure~\ref{fig:overview}\\\hline
\(\ev(P)\) & the sequence of events that performs the command \(P\) &
  \(\ev(\app_0)=\wrap\,\meet\) (Table~\ref{tab:commands})\\\hline
\(\delta_c=c-z\) & offset of a word clock during a frame & at a
  boundary it is the stored value\\\hline
\(\gFrame(P,Q)\) & gadget performing \(P\) on \(x\) and \(Q\) on \(y\)
  in one frame & \(\gFrame(\app_1,\app_0)\),
  Figure~\ref{fig:frame}(a)\\\hline
\(\gTile(u,v)\) & chain of frame gadgets; appends \(u\) to the top word
  \(u_J\) encoded by \(x\) and \(v\) to the bottom word \(v_J\) encoded
  by \(y\) & after \(\tA\), \(\gTile(\tB)\) appends \(\tw{10}\) and
  \(\bw0\) (Figure~\ref{fig:tiles})\\\hline
\(\gInit\), \(\gCheck\) & make \(x=y=\frac12\); test \(x=y\) through
  \(x=1\wedge y=1\) & Figure~\ref{fig:initcheck}\\\hline
\(\qe\), \(\qp\), \(f\) & hub before the first tile, hub after a tile, final
  location & Figure~\ref{fig:automaton}\\
\bottomrule
\end{tabular}
\end{table}

\section{Timed automata with additive constraints}\label{sec:ta}

Let \(X\) be a finite set of clocks. \emph{Guards} over \(X\) are
generated by the grammar
\[
  g\ ::=\ c\bowtie n\ \mid\ c-d\bowtie n\ \mid\ c+d\bowtie n\ \mid\
  g\wedge g ,
\]
where \(c,d\in X\), \(n\in\mathbb N\) and \({\bowtie}\in\{<,=,>\}\). We
write \(G(X)\) for the set of guards. B\'erard and Dufourd~\cite{BD}
also allow disjunctions and negations of atoms; since our automata use
conjunctions only, Theorem~\ref{thm:main} holds a fortiori for their
class.

\begin{definition}[timed automaton]\label{def:ta}
A \emph{timed automaton with additive constraints} is a tuple
\(\Aut=(L,\ell_0,F,\Sigma,X,\Delta)\), where \(L\) is a finite set of
\emph{locations}, \(\ell_0\in L\) is the \emph{initial location},
\(F\subseteq L\) is the set of \emph{final locations}, \(\Sigma\) is a
finite alphabet, \(X\) is a finite set of clocks, and
\(\Delta\subseteq L\times G(X)\times\Sigma\times2^{X}\times L\) is a
finite set of \emph{edges}.
\end{definition}

An edge \((\ell,g,a,R,\ell')\) leads from \(\ell\) to \(\ell'\). It has
the guard \(g\) and the letter \(a\), and it resets the clocks in
\(R\). All automata in this paper have the three clocks
\(X=\{x,y,z\}\) and a single letter, so we omit the letter and write the
edge as \(\ell\xrightarrow{g;\,R}\ell'\). In figures we write the guard
above an arrow and the resets below it, in the form \(c:=0\).

A \emph{valuation} \(\nu\) assigns a real number \(\nu(c)\ge0\) to every
clock \(c\); when the valuation is clear from the context we simply
write \(c\) for its value. It \emph{satisfies} a guard \(g\), written
\(\nu\models g\), if every atom of \(g\) holds when each clock \(c\) is
replaced by \(\nu(c)\). For \(d\ge0\), the valuation \(\nu+d\) adds \(d\)
to every clock, and for a set \(R\) of clocks, \(\nu[R:=0]\) sets the
clocks in \(R\) to zero and keeps the others.

A \emph{configuration} is a pair \((\ell,\nu)\) of a location and a
valuation. For \(d\ge0\) and an edge \(e=(\ell,g,a,R,\ell')\) there is a
\emph{move}
\[
  (\ell,\nu)\xrightarrow{\;d,\,e\;}\bigl(\ell',(\nu+d)[R:=0]\bigr)
  \qquad\text{if }\nu+d\models g :
\]
the automaton waits for \(d\) time units and then takes \(e\). Thus a
guard is checked after the waiting and before the resets, and several
moves may take place at the same instant. A \emph{run} is an
alternating sequence of configurations and moves
\[
  (\ell_0,\nu_0)\xrightarrow{\;d_1,\,e_1\;}(\ell_1,\nu_1)
  \xrightarrow{\;d_2,\,e_2\;}\cdots
  \xrightarrow{\;d_k,\,e_k\;}(\ell_k,\nu_k)
\]
that starts in the initial location with all clocks zero, that is,
\(\nu_0(c)=0\) for every clock \(c\). It \emph{reads} the timed word
\((a_1,\tau_1)(a_2,\tau_2)\cdots(a_k,\tau_k)\), where \(a_i\) is the
letter of \(e_i\) and \(\tau_i=d_1+\dots+d_i\) is the time at which
\(e_i\) is taken. Timestamps are thus measured from the start of the
run, not from the previous letter, and
\(\tau_1\le\tau_2\le\dots\le\tau_k\). The run is \emph{accepting} if
\(\ell_k\in F\), and the \emph{language} \(\mathcal L(\Aut)\) is the set
of timed words read by accepting runs. The \emph{emptiness problem}
asks whether \(\mathcal L(\Aut)=\emptyset\). When there is a single
letter, \(\mathcal L(\Aut)\) is nonempty exactly when some run reaches a
final location.

\begin{example}[one move]\label{ex:move}
Let \(z=0.2\) and \(x=0.3\), and consider an edge with guard \(z+x=1\)
that resets \(x\). The sum \(z+x\) equals \(0.5\) and grows at rate
two, so the guard holds after exactly \(d=0.25\), when \(z=0.45\) and
\(x=0.55=1-z\). After the move \(z=0.45\) and \(x=0\). No other delay
enables this edge.
\end{example}

\section{Words as numbers}\label{sec:words}

An instance of PCP is a finite list of \emph{tiles}
\((u_1,v_1),\dots,(u_n,v_n)\), each a pair of words over some alphabet.
For a sequence \(J=i_1i_2\cdots i_k\) of indices we write
\(u_J=u_{i_1}u_{i_2}\cdots u_{i_k}\) and
\(v_J=v_{i_1}v_{i_2}\cdots v_{i_k}\). The sequence is a \emph{solution}
if \(k\ge1\) and \(u_J=v_J\); a tile may be used any number of times.
Post proved that it is undecidable whether an instance has a
solution~\cite{Post}. We assume that the alphabet is
\(\{\str0,\str1\}\). We replace every letter by a binary block, all blocks
being distinct and of the same positive length. Two concatenations of
blocks are equal exactly when the original words are equal, because
they can be decoded block by block.

\begin{example}[the running example]\label{ex:running}
Our PCP instance has two tiles, \(\tA=(\tw0,\bw{01})\) and
\(\tB=(\tw{10},\bw0)\). Top words are printed in blue and bottom words
in orange, the colours of the clocks \(x\) and \(y\) that will store
them. Neither tile is a solution on its own, and neither is
\(\tB\tA\), because \(\str{100}\neq\str{001}\). The sequence
\(\tA\tB\) is a solution:
\[
  u_{\tA\tB}=\tw0\,\tw{10}=\str{010}=\bw{01}\,\bw0=v_{\tA\tB}.
\]
After the first tile the words \(\tw0\) and \(\bw{01}\) differ, yet the
sequence can still be completed to a solution. So it does not suffice
to remember whether the two words agree so far; the automaton keeps
both words.
\end{example}

\begin{figure}[t]
\centering
\begin{tikzpicture}[font=\small,
    wnode/.style={rounded corners=2pt,draw=ink,fill=white,inner sep=3pt,
                  align=center},
    onp/.style={fill=ink!7,line width=1pt},
    tedge/.style={->,draw=ink!70,line width=.6pt},
    tpath/.style={->,draw=ink,line width=1.4pt}]
  \node[wnode,onp] (e)  at (0,0)       {\(\varepsilon\)\\[-1pt]\(\tfrac12=(0.1)_2\)};
  \node[wnode,onp] (a)  at (-3.5,-1.45) {\(\str0\)\\[-1pt]\(\tfrac14=(0.01)_2\)};
  \node[wnode]     (b)  at (3.5,-1.45)  {\(\str1\)\\[-1pt]\(\tfrac34=(0.11)_2\)};
  \node[wnode]     (aa) at (-5.4,-3.0)  {\(\str{00}\)\\[-1pt]\(\tfrac18=(0.001)_2\)};
  \node[wnode,onp] (ab) at (-1.75,-3.0) {\(\str{01}\)\\[-1pt]\(\tfrac58=(0.101)_2\)};
  \node[wnode]     (ba) at (1.75,-3.0)  {\(\str{10}\)\\[-1pt]\(\tfrac38=(0.011)_2\)};
  \node[wnode]     (bb) at (5.4,-3.0)   {\(\str{11}\)\\[-1pt]\(\tfrac78=(0.111)_2\)};
  \node[wnode,onp] (aba) at (-1.75,-4.6) {\(\str{010}\)\\[-1pt]\(\tfrac5{16}=(0.0101)_2\)};
  \draw[tpath] (e) -- node[lab,above left,pos=.45]{\(\app_0\)} (a);
  \draw[tedge] (e) -- node[lab,above right,pos=.45]{\(\app_1\)} (b);
  \draw[tedge] (a) -- node[lab,left,pos=.4]{\(\app_0\)} (aa);
  \draw[tpath] (a) -- node[lab,right,pos=.4]{\(\app_1\)} (ab);
  \draw[tedge] (b) -- node[lab,left,pos=.4]{\(\app_0\)} (ba);
  \draw[tedge] (b) -- node[lab,right,pos=.4]{\(\app_1\)} (bb);
  \draw[tpath] (ab) -- node[lab,right]{\(\app_0\)} (aba);
\end{tikzpicture}
\caption{Words and the numbers that store them. Each edge appends a bit,
that is, applies \(\app_0\) or \(\app_1\) to the stored number. Read
after the binary point, the expansion of \(E(w)\) lists the bits of
\(w\) backwards, followed by the end marker \(1\). The highlighted path
builds \(\str{010}\), the common word of the solution \(\tA\tB\).}
\label{fig:tree}
\end{figure}
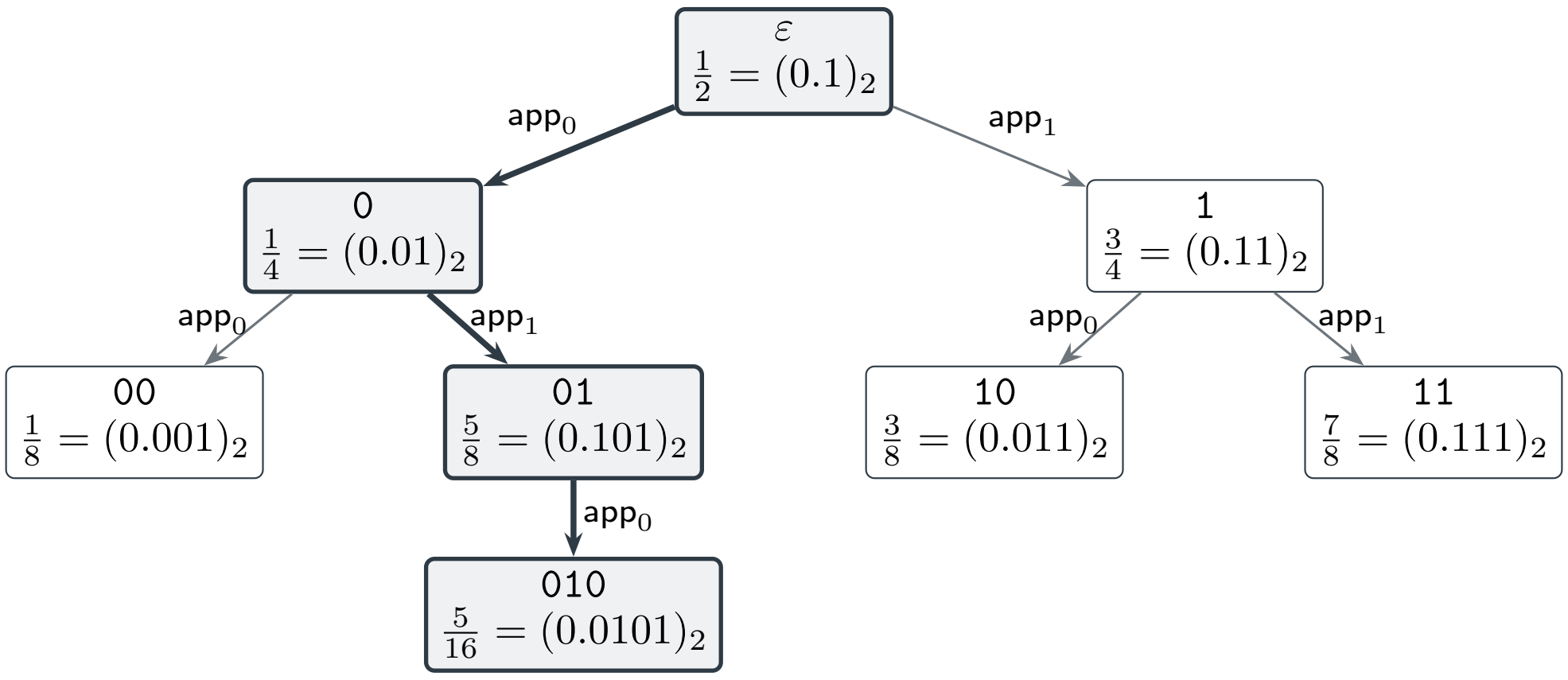

To store a word in a clock we turn it into a number. For a bit \(b\)
and a real number \(r\) let
\[
  \app_b(r)=\frac{b+r}2 ,
\]
the midpoint of \(b\) and \(r\). The \emph{encoding} of a binary word
is defined by
\[
  E(\varepsilon)=\tfrac12,\qquad E(wb)=\app_b\bigl(E(w)\bigr).
\]
In binary notation, if \(r=(0.\,d_1d_2d_3\cdots)_2\), then
\(\app_b(r)=\frac{b+r}{2}=(0.\,b\,d_1d_2d_3\cdots)_2\): the new bit
\(b\) is written right after the binary point and all older digits move
one place to the right. Starting from \(E(\varepsilon)=\frac12=(0.1)_2\)
and appending \(b_1,b_2,\dots,b_k\) in turn, each new bit is written in
front of the earlier ones. Hence
\[
  E(b_1b_2\cdots b_k)=(0.\,b_k\,b_{k-1}\cdots b_1\,1)_2 :
\]

the bits appear in reverse order and are followed by a final \(1\),
which comes from \(E(\varepsilon)=\frac12\). For example
\(E(\str0)=(0.01)_2=\frac14\), \(E(\str{01})=(0.101)_2=\frac58\) and
\(E(\str{010})=(0.0101)_2=\frac5{16}\); see Figure~\ref{fig:tree}. The
final \(1\) marks where the word ends. Had we started from
\(E(\varepsilon)=0\), the words \(\varepsilon\), \(\str0\) and
\(\str{00}\) would all be encoded by \(0\).

\begin{lemma}[encoding]\label{lem:enc}
For every word \(w\) over $\{\str0, \str1\}$,  \(E(w)\in(0,1)\). If \(E(w)=E(w')\), then
\(w=w'\).
\end{lemma}

\begin{proof}
For \(w=b_1\cdots b_k\) we show by induction on \(k\) that
\[
  E(w)=\frac{N_w}{2^{k+1}},\qquad
  N_w=1+\sum_{j=1}^{k}2^{j}b_j .
\]
For \(k=0\) both sides equal \(\frac12\). Appending a bit \(b\) gives
\(E(wb)=\frac{b+E(w)}2\), which doubles the denominator and adds
\(2^{k+1}b\) to the numerator, as the formula for \(wb\) requires.

The numerator \(N_w\) is odd, because it is \(1\) plus even terms, and
\(1\le N_w\le 1+\sum_{j=1}^{k}2^j=2^{k+1}-1\). Hence
\(E(w)\in(0,1)\). Moreover, an odd number has no common factor with
the power of two \(2^{k+1}\), so the fraction is in lowest terms. A
number has only one representation in lowest terms, so if
\(E(w)=E(w')\), then \(w\) and \(w'\) have the same denominator,
\(2^{k+1}=2^{k'+1}\), and hence the same length \(k=k'\).

It remains to recover the bits. Since the powers \(2^0,2^1,\dots,2^k\)
are distinct and each \(b_j\in\{0,1\}\), the number \(N_w\) has the
binary expansion
\[
  N_w=(b_k\,b_{k-1}\cdots b_1\,1)_2 ,
\]
written with exactly \(k+1\) digits (with leading zeros if \(b_k=0\)).
Thus \(E(w)=E(w')\) gives \(N_w=N_{w'}\) with the same number of
digits, so the two expansions agree digit by digit, and
\(b_j=b'_j\) for all \(j\). Hence \(w=w'\).
\end{proof}

A tile appends its top word to the word stored in \(x\) and its bottom
word to the word stored in \(y\), but the two words of a tile may have
different lengths, as in \(\tA=(\tw0,\bw{01})\). Both word clocks are
driven by the same frames, so while \(y\) appends the second bit of
\(\bw{01}\), the clock \(x\) must keep its word. We therefore use three
\emph{commands}, which are functions on stored values:
\[
  \hold(r)=r,\qquad \app_0(r)=\frac r2,\qquad \app_1(r)=\frac{1+r}2 .
\]
A tile \((u,v)\) is processed in \(m=\max\{1,|u|,|v|\}\) frames. In
frame \(j\), the command for \(x\) is \(\app_b\) if the \(j\)-th bit of
\(u\) is \(b\), and \(\hold\) if \(j>|u|\); the command for \(y\) is
chosen in the same way from \(v\). Let \(U\) and \(V\) be the top and
the bottom word built before the tile, so that \(x\) stores \(E(U)\)
and \(y\) stores \(E(V)\). After the tile they store \(E(Uu)\) and
\(E(Vv)\), by the definition of \(E\). We use at least one frame
even if both words of a tile are empty, so that every tile is
realized by at least one transition.

\begin{example}[commands of the running example]\label{ex:commands}
Tile \(\tA=(\tw0,\bw{01})\) takes two frames, with commands \((\app_0,\app_0)\) and
\((\hold,\app_1)\) for \((x,y)\). Tile \(\tB=(\tw{10},\bw0)\) takes the frames
\((\app_1,\app_0)\) and \((\app_0,\hold)\). Starting from
\(E(\varepsilon)=\frac12\) in both clocks, tile \(\tA\) produces
\[
  x\colon\ \tfrac12\mapsto\tfrac14\mapsto\tfrac14=E(\tw0),\qquad
  y\colon\ \tfrac12\mapsto\tfrac14\mapsto\tfrac58=E(\bw{01}),
\]
and tile \(\tB\) then produces
\(x\colon\frac14\mapsto\frac58\mapsto\frac5{16}=E(\str{010})\) and
\(y\colon\frac58\mapsto\frac5{16}\mapsto\frac5{16}=E(\str{010})\). These
are the stored values at the frame boundaries in
Figure~\ref{fig:overview}. Table~\ref{tab:tiles} lists these commands
frame by frame.
\end{example}
\FloatBarrier

\section{Gadgets}\label{sec:gadgets}

Section~\ref{sec:words} described the commands as functions on numbers.
We now implement them in an automaton whose only updates are resets to
zero: first for one word clock during one frame, then for both word
clocks during the same frame, and finally for whole tiles.

\subsection{One word clock in one frame: the Command Gadget}

A \emph{frame} starts at a moment when \(z=0\) and ends with the
\emph{tick}, an edge with guard \(z=1\) that resets \(z\) and nothing
else. No other edge inside a frame resets \(z\). So inside a frame,
\(z\) is the time elapsed since the frame started, and every frame lasts
exactly one time unit. The instant at which a frame starts is a
\emph{boundary}, and the values of \(x\) and \(y\) at a boundary are
the \emph{stored values}.

Consider one word clock \(c\in\{x,y\}\). If \(c\) is last reset at time
\(t\) of a frame, it shows \(1-t\) at the tick, and the tick does not
change it. The value stored for the next frame is therefore determined
by the time of the last reset of \(c\). We call the following two kinds
of edges the \emph{events on} \(c\). Each of them resets \(c\) and no
other clock:
\[
  \wrap_c:\ \text{guard } c=1,\ \text{reset } c:=0;\qquad
  \meet_c:\ \text{guard } z+c=1,\ \text{reset } c:=0 .
\]
A wrap fires when \(c\) reaches \(1\) and restarts it from \(0\). A meet fires when \(c\) equals
\(1-z\), the time left in the frame. After that reset \(c\) rises again
until the tick, so it ends the frame at the height at which it met the
time left.

To analyze events we track the \emph{offset}
\[
  \delta_c=c-z
\]
instead of \(c\) itself. At a boundary \(z=0\), so the offset is the
stored value. Since \(c\) and \(z\) increase at the same rate, the
offset does not change while time passes. Each event changes it by a
fixed rule.

\begin{lemma}[offsets]\label{lem:offset}
Consider a part of a run within one frame, so that \(z\) is not reset
except by the tick that ends the frame. Let \(c\in\{x,y\}\), let \(c'\)
be the other word clock, and let \(\delta\) be the current offset of
\(c\).
\begin{enumerate}[label=(\alph*),nosep]
\item Waiting and events on \(c'\) do not change \(\delta\).
\item \(\wrap_c\) can be taken only at the moment when \(z=1-\delta\).
  After the event the offset of \(c\) is \(\delta-1\).
\item \(\meet_c\) can be taken only at the moment when
  \(z=\frac{1-\delta}2\). After the event the offset of \(c\) is
  \(\frac{\delta-1}2\).
\item The tick can be taken only when \(z=1\). After the event
  \(c=1+\delta\) and \(z=0\).
\end{enumerate}
\end{lemma}

\begin{proof}
(a) Waiting adds the same amount to \(c\) and to \(z\). An event on
\(c'\) resets \(c'\) and no other clock, so it changes neither \(c\) nor
\(z\). In the remaining cases, \(c=z+\delta\)
at the moment when the edge is taken. (b) The guard \(c=1\) says
\(z=1-\delta\). After the reset \(c=0\), so the offset is
\(-z=\delta-1\). 

(c) The guard \(z+c=1\) says \(2z+\delta=1\). After
the reset the offset is \(-z=-\frac{1-\delta}2\). (d) The tick changes
\(z\) from \(1\) to \(0\) and leaves \(c=1+\delta\).
\end{proof}

So the effect of a frame on a word clock is pure arithmetic on its
offset. By Lemma~\ref{lem:offset}, waiting does not change the offset,
and each event changes it by a fixed function:
\[
  \wrap\colon\ \delta\mapsto\delta-1,\qquad
  \meet\colon\ \delta\mapsto\frac{\delta-1}{2},\qquad
  \text{tick}\colon\ \delta\mapsto\delta+1 .
\]
The first two are rules~(b) and~(c). The third is rule~(d): at the tick
the clock shows \(1+\delta\), and since \(z\) is then reset to \(0\),
this value is also the offset at the start of the next frame, that is,
the stored value. Hence, for a word clock that stores \(r\) at the start
of a frame, the value stored for the next frame is obtained by starting
from \(\delta=r\), applying the maps of the events on that clock in the
order in which they occur, and applying the tick map last. Events on the
other word clock do not matter, by Lemma~\ref{lem:offset}(a).

Commands say what a frame does to the stored value; events are the
edges of the automaton that realize it. Each command \(P\) is realized
by a word \(\ev(P)\) of events:
\[
  \ev(\hold)=\wrap,\qquad
  \ev(\app_0)=\wrap\;\meet,\qquad
  \ev(\app_1)=\meet .
\]

For a command \(P\) and a word clock \(c\), the \emph{command gadget} of
\(P\) on \(c\) is a path of edges that carries the events of \(\ev(P)\)
on \(c\), in this order; the top row of Figure~\ref{fig:commands} shows
the three command gadgets. Each arrow below shows the offset \(\delta=c-z\) of the word clock after
the labelled event, starting from the stored value \(r\) at the start of
the frame.
\begin{align*}
  \hold:\quad & r\ \xrightarrow{\ \wrap\ }\ r-1\ \xrightarrow{\ \text{tick}\ }\ r,\\
  \app_0:\quad & r\ \xrightarrow{\ \wrap\ }\ r-1\ \xrightarrow{\ \meet\ }\
     \frac{r-2}{2}\ \xrightarrow{\ \text{tick}\ }\ \frac r2,\\
  \app_1:\quad & r\ \xrightarrow{\ \meet\ }\ \frac{r-1}{2}\
     \xrightarrow{\ \text{tick}\ }\ \frac{1+r}{2},
\end{align*}
and in each case the final value is \(P(r)\), that is, \(\hold(r)\),
\(\app_0(r)\) and \(\app_1(r)\) for the three commands.

The plots in Figure~\ref{fig:commands} also show why the command gadgets
are built this way. A hold cannot simply do nothing: every clock
advances by exactly one time unit during a frame, so without a reset
\(c\) would show \(r+1\) at the tick, and the wrap removes this one unit.
To append \(\str1\), a single meet suffices. The clock rises from \(r\)
while the time left falls from \(1\), and they meet at the midpoint
\(\frac{1+r}2\). To append \(\str0\) we need the midpoint of \(0\) and
\(r\) instead, so we first wrap. At that moment the time left is
exactly \(r\), and the clock, restarted from \(0\), meets it at
\(\frac r2\).

Table~\ref{tab:commands} lists the event times of the three command
gadgets, and Lemma~\ref{lem:command} states their effect in the form
used in the rest of the paper.

\begin{table}[t]
\centering
\caption{The command gadgets, for a word clock that stores
\(r\in(0,1)\) at the start of the frame.}
\label{tab:commands}
\renewcommand{\arraystretch}{1.45}
\begin{tabular}{@{}llll@{}}
\toprule
Command \(P\) & Events \(\ev(P)\) & Event times (values of \(z\)) &
  Stored value after the tick\\
\midrule
\(\hold\) & \(\wrap\) & \(1-r\) & \(r\)\\
\(\app_0\) & \(\wrap,\ \meet\) & \(1-r,\ \ 1-\frac r2\) & \(\frac r2\)\\
\(\app_1\) & \(\meet\) & \(\frac{1-r}2\) & \(\frac{1+r}2\)\\
\bottomrule
\end{tabular}
\end{table}

\begin{lemma}[command gadgets]\label{lem:command}
Let \(r\in(0,1)\) and let \(P\in\{\hold,\app_0,\app_1\}\) be a command,
so that \(P(r)\) is \(r\), \(\frac r2\) or \(\frac{1+r}2\), respectively.
Suppose a word clock \(c\) has offset \(r\) and then undergoes the
events of \(\ev(P)\) in order. These events take place exactly at the
times listed in Table~\ref{tab:commands}; the times lie strictly between
\(0\) and \(1\) and increase. After the last event the offset \(\delta\)
of \(c\) satisfies \(1+\delta=P(r)\).
\end{lemma}
\begin{proof}
We apply Lemma~\ref{lem:offset}.
For \(P=\hold\), the wrap occurs at \(1-r\) and leaves the offset
\(r-1\), and \(1+(r-1)=r=\hold(r)\).
For \(P=\app_1\), the meet occurs at \(\frac{1-r}2\) and leaves the
offset \(\frac{r-1}2\), and \(1+\frac{r-1}2=\frac{1+r}2=\app_1(r)\).
For \(P=\app_0\), the wrap occurs at \(1-r\) and leaves the offset
\(r-1\). The meet then occurs at \(\frac{1-(r-1)}2=1-\frac r2\) and
leaves the offset \(\frac{r-2}2\), and
\(1+\frac{r-2}2=\frac r2=\app_0(r)\).

Since \(0<r<1\), we have \(0<\frac{1-r}2<1\), and
\(0<1-r<1-\frac r2<1\). Hence all event times lie strictly between
\(0\) and \(1\), and for \(\app_0\) the wrap (at \(1-r\)) comes strictly
before the meet (at \(1-\frac r2\)), because \(r>0\).
\end{proof}

\definecolor{leftcol}{HTML}{B03060}   
\begin{figure}[t]
\centering
\begin{tikzpicture}[font=\small,
    remain/.style={draw=leftcol,dash pattern=on 5pt off 3pt,line width=.9pt},
    drop/.style={-{Stealth[length=1.6mm]},line width=.6pt}]
  \newcommand{\regaxes}{%
    \draw[gray!55] (0,0) -- (3.6,0);
    \draw[gray!55] (0,0) -- (0,2.05);
    \draw[gray!50,densely dotted] (0,1.9) -- (3.6,1.9);
    \draw[remain] (0,1.9) -- node[font=\tiny,above,sloped,pos=.15,text=leftcol]{\(1-z\)} (3.6,0);
    \node[font=\tiny,anchor=east] at (0,1.9) {\(1\)};
    \node[font=\tiny,anchor=north east] at (0,0) {\(0\)};
    \node[font=\tiny,anchor=north] at (3.6,0) {\(1\)};}
  \begin{scope}
    \node[font=\small] at (1.8,3.95) {\(\hold\): keep};
    \node[sloc] (h0) at (0.5,3.25) {};
    \node[sloc] (h1) at (3.1,3.25) {};
    \draw[edge] (h0) -- node[lab,above]{\(\wrap_c\)} (h1);
    \regaxes
    \draw[ink,trace] (0,0.76) -- (2.16,1.9);
    \draw[ink,drop] (2.16,1.9) -- (2.16,0);
    \draw[ink,trace] (2.16,0) -- (3.6,0.76);
    \filldraw[fill=white,draw=ink,line width=.8pt] (2.16,1.9) circle (1.8pt);
    \node[font=\tiny,anchor=south west] at (2.2,1.95) {\(\wrap_c\)};
    \node[font=\scriptsize,anchor=east] at (0,0.76) {\(r\)};
    \node[font=\scriptsize,anchor=west] at (3.6,0.76) {\(r\)};
    \node[font=\tiny,anchor=north] at (2.16,0) {\(1-r\)};
  \end{scope}
  \begin{scope}[xshift=5.15cm]
    \node[font=\small] at (1.8,3.95) {\(\app_0\): append \(\str0\)};
    \node[sloc] (a0) at (0.3,3.25) {};
    \node[sloc] (a1) at (1.8,3.25) {};
    \node[sloc] (a2) at (3.3,3.25) {};
    \draw[edge] (a0) -- node[lab,above]{\(\wrap_c\)} (a1);
    \draw[edge] (a1) -- node[lab,above]{\(\meet_c\)} (a2);
    \regaxes
    \draw[ink,trace] (0,0.76) -- (2.16,1.9);
    \draw[ink,drop] (2.16,1.9) -- (2.16,0);
    \draw[ink,trace] (2.16,0) -- (2.88,0.38);
    \draw[ink,drop] (2.88,0.38) -- (2.88,0);
    \draw[ink,trace] (2.88,0) -- (3.6,0.38);
    \draw[gray,densely dotted] (2.88,0.38) -- (3.6,0.38);
    \filldraw[fill=white,draw=ink,line width=.8pt] (2.16,1.9) circle (1.8pt);
    \filldraw[fill=white,draw=ink,line width=.8pt] (2.88,0.38) circle (1.8pt);
    \node[font=\tiny,anchor=south west] at (2.2,1.95) {\(\wrap_c\)};
    \node[font=\tiny,anchor=south west,text=leftcol] at (2.9,0.45) {\(\meet_c\)};
    \node[font=\scriptsize,anchor=east] at (0,0.76) {\(r\)};
    \node[font=\scriptsize,anchor=west] at (3.6,0.38) {\(\frac r2\)};
    \node[font=\tiny,anchor=north] at (2.1,0) {\(1-r\)};
    \node[font=\tiny,anchor=north] at (2.95,-0.16) {\(1-\frac r2\)};
  \end{scope}
  \begin{scope}[xshift=10.3cm]
    \node[font=\small] at (1.8,3.95) {\(\app_1\): append \(\str1\)};
    \node[sloc] (b0) at (0.5,3.25) {};
    \node[sloc] (b1) at (3.1,3.25) {};
    \draw[edge] (b0) -- node[lab,above]{\(\meet_c\)} (b1);
    \regaxes
    \draw[ink,trace] (0,0.76) -- (1.08,1.33);
    \draw[ink,drop] (1.08,1.33) -- (1.08,0);
    \draw[ink,trace] (1.08,0) -- (3.6,1.33);
    \draw[gray,densely dotted] (1.08,1.33) -- (3.6,1.33);
    \filldraw[fill=white,draw=ink,line width=.8pt] (1.08,1.33) circle (1.8pt);
    \node[font=\tiny,anchor=south west,text=leftcol] at (1.15,1.42) {\(\meet_c\)};
    \node[font=\scriptsize,anchor=east] at (0,0.76) {\(r\)};
    \node[font=\scriptsize,anchor=west] at (3.6,1.33) {\(\frac{1+r}2\)};
    \node[font=\tiny,anchor=north] at (1.08,0) {\(\frac{1-r}2\)};
  \end{scope}
  \node[font=\scriptsize,anchor=west] at (0,-0.85)
    {\(\wrap_c\): guard \(c=1\), reset \(c:=0\)};
  \node[font=\scriptsize,anchor=west] at (5.15,-0.85)
    {\(\meet_c\): guard \(z+c=1\), reset \(c:=0\)};
  \draw[remain] (0,-1.3) -- (0.6,-1.3);
  \node[font=\scriptsize,anchor=west] at (0.65,-1.3) {time left in the frame, \(1-z\)};
  \draw[gray!50,densely dotted] (5.15,-1.3) -- (5.75,-1.3);
  \node[font=\scriptsize,anchor=west] at (5.8,-1.3) {the level \(c=1\)};
  \draw[ink,trace] (10.3,-1.3) -- (10.9,-1.3);
  \node[font=\scriptsize,anchor=west] at (10.95,-1.3) {value of \(c\)};
  \draw[ink,drop] (0.3,-1.6) -- (0.3,-2.0);
  \node[font=\scriptsize,anchor=west] at (0.65,-1.8) {reset of \(c\) to \(0\)};
\end{tikzpicture}
\caption{The three command gadgets for a word clock \(c\) (top), and
the value of \(c\) during one frame in which it starts by storing
\(r\), here \(r=0.4\) (bottom; time runs from \(0\) to \(1\) along the
horizontal axis). A wrap fires when \(c\) reaches \(1\); a meet fires
when \(c\) meets the crimson dashed line, the time left in the frame,
that is, where \(z+c=1\). Arrows show resets. After its last reset,
\(c\) rises until the frame ends. So its final value is \(1\) minus the
time of its last reset: \(r\) for \(\hold\), \(\frac r2\) for \(\app_0\)
and \(\frac{1+r}2\) for \(\app_1\). After a meet, the final value is the
height of the meeting point (dotted).}
\label{fig:commands}
\end{figure}
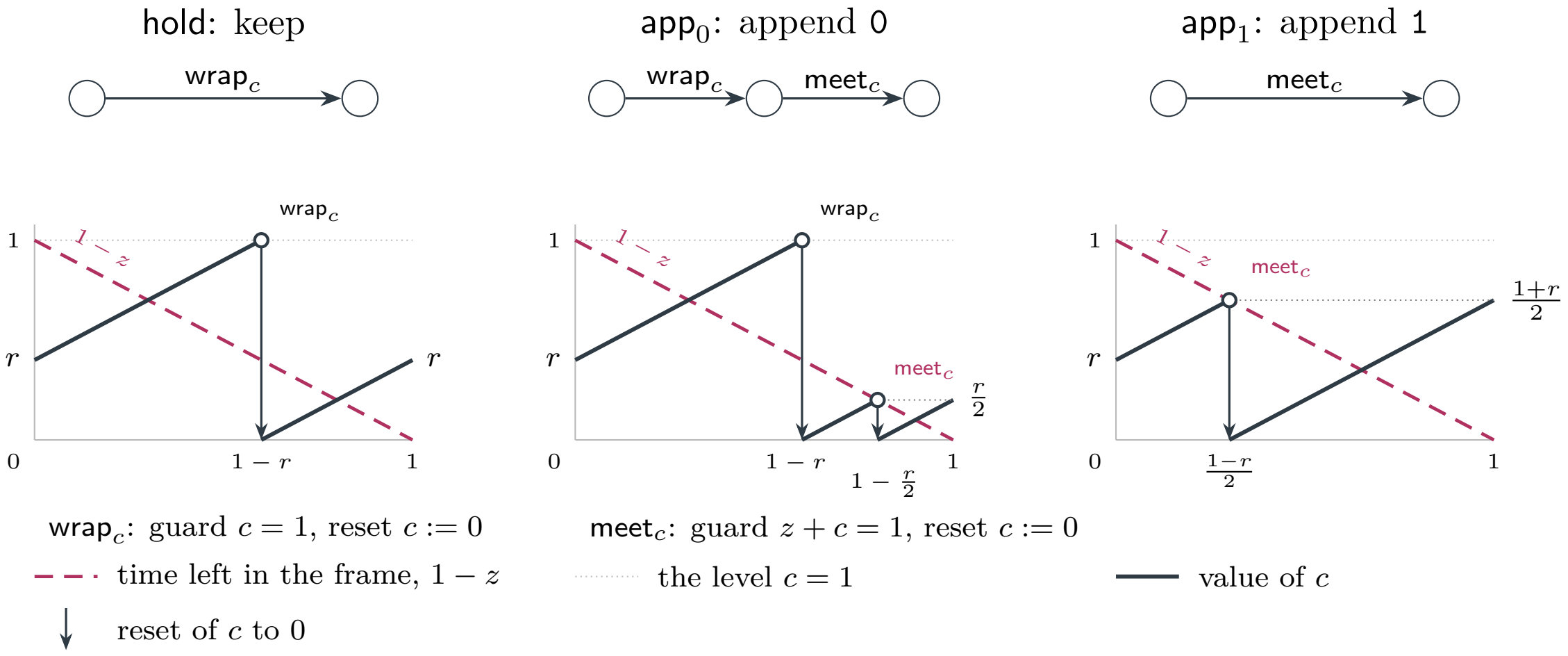
\subsection{Two word clocks in one frame: the Frame Gadget}

In every frame both word clocks carry out their commands, and there is
only one frame clock. When should the events on \(x\) happen relative
to those on \(y\)? Their times depend on the stored values, and every
order occurs. Consider again the running example of
Example~\ref{ex:running}, with tiles \(\tA=(\tw0,\bw{01})\) and
\(\tB=(\tw{10},\bw0)\), and its frames as listed in
Example~\ref{ex:commands}. Within a frame, the moment at which each event fires is determined by
the stored value of its own clock: for instance, a wrap of \(x\) fires
at \(z=1-r\) if \(x\) stores \(r\). The two clocks therefore have
independent schedules, and which event comes first depends on the
stored values. In the second frame of \(\tA\) (stored values
\(\frac14,\frac14\), commands \(\hold,\app_1\)), the meet of \(y\) at
\(\frac38\) comes before the wrap of \(x\) at \(\frac34\). In the first
frame of \(\tB\) (stored values \(\frac14,\frac58\), commands
\(\app_1,\app_0\)), the meet of \(x\) and the wrap of \(y\) both happen
at \(\frac38\). No fixed order works for all stored values, and the
automaton cannot compare them. So the frame gadget offers every order.
Each guard holds at a single instant, so a path that takes an event
too late is blocked, and only the orders that agree with the actual
event times can be completed.

\begin{definition}[frame gadget]\label{def:frame}
Let \(P,Q\) be commands with \(\ev(P)=\alpha_1\cdots\alpha_k\) and
\(\ev(Q)=\beta_1\cdots\beta_\ell\). The gadget \(\gFrame(P,Q)\) has a
location \((i,j)\) for each \(0\le i\le k\) and \(0\le j\le\ell\), with
entry \((0,0)\), and one more location, its exit. From \((i,j)\) there
is an edge carrying the event \(\alpha_{i+1}\) on \(x\) to
\((i+1,j)\) if \(i<k\), and an edge carrying \(\beta_{j+1}\) on \(y\)
to \((i,j+1)\) if \(j<\ell\). From \((k,\ell)\) the tick leads to the
exit.
\end{definition}

So \(\gFrame(P,Q)\) is the product of the command gadgets for \(P\) on
\(x\) and for \(Q\) on \(y\), with the tick at the end. Location
\((i,j)\) records that \(i\) events on \(x\) and \(j\) events on \(y\)
have happened. These locations are names in the finite control; no
clock counts events. Since \(k,\ell\le2\), a frame gadget has at most
nine locations besides its exit. We say that a run \emph{enters} a
gadget with values \(r,s\) when it arrives at the entry of the gadget
with \(x=r\), \(y=s\) and \(z=0\).

\begin{lemma}[frame gadget]\label{lem:frame}
Suppose a run enters \(\gFrame(P,Q)\) with values \(r,s\in(0,1)\).
\begin{enumerate}[label=(\alph*),nosep]
\item (Exactness.) If the run reaches the exit, it does so exactly one
  time unit after entering, and then \(x=P(r)\), \(y=Q(s)\) and
  \(z=0\).
\item (Existence.) The run can be continued so that it reaches the exit.
\end{enumerate}
\end{lemma}

\begin{proof}
(a) Inside the gadget only the tick resets \(z\), and the tick is the last
edge of the gadget: it leads to the exit. A path from \((0,0)\) to \((k,\ell)\) makes \(k\) steps to
the right and \(\ell\) steps up. So the run performs exactly the events
\(\alpha_1,\dots,\alpha_k\) on \(x\), in this order, interleaved in
some way with exactly the events \(\beta_1,\dots,\beta_\ell\) on \(y\).
By Lemma~\ref{lem:offset}(a), neither waiting nor the events on \(y\)
change the offset of \(x\). By Lemma~\ref{lem:offset}(b,c), each event
on \(x\) changes it by the fixed rule. Hence, when the run reaches
\((k,\ell)\), the offset \(\delta\) of \(x\) is the one computed in
Lemma~\ref{lem:command}, with \(1+\delta=P(r)\), whatever the
interleaving was. The same holds for \(y\) and \(Q(s)\). The tick takes
place when \(z=1\), that is, one time unit after entry, and leaves
\(x=P(r)\), \(y=Q(s)\) and \(z=0\) by Lemma~\ref{lem:offset}(d).

(b) By Lemma~\ref{lem:command}, the events \(\alpha_1,\dots,\alpha_k\)
on \(x\) are due at times \(t_1<\dots<t_k\) of the frame, and the events
\(\beta_1,\dots,\beta_\ell\) on \(y\) are due at times
\(t'_1<\dots<t'_\ell\); all these times lie in \((0,1)\). Merge the two
lists into one sequence ordered by time. If an \(x\)-event and a
\(y\)-event are due at the same time, place either one first. Because
the times of each clock strictly increase, the merged sequence still
lists \(\alpha_1,\dots,\alpha_k\) in order and
\(\beta_1,\dots,\beta_\ell\) in order. So it describes a path of the
grid from \((0,0)\) to \((k,\ell)\). Follow the corresponding edges,
waiting before each event until its time. The waiting times are
nonnegative because the sequence is ordered by time, and the first
time is positive.

Each guard holds at its time: by Lemma~\ref{lem:offset}, the offset of
the clock concerned is exactly the one assumed in
Lemma~\ref{lem:command}, because events on the other clock do not
change it. If an \(x\)-event and a \(y\)-event are due at the same
time, they are taken one after the other with zero delay; the first
resets only its own clock, so the guard of the second still holds.
After the last event, whose time is smaller than \(1\), wait until
\(z=1\) and take the tick.
\end{proof}

Part~(a) is what rules out cheating. A run chooses its own path through
the grid and may wait before each edge, but the guards are equalities,
so a wrong choice cannot be completed, and every completed path yields
exactly \(P(r)\) and \(Q(s)\), whatever the interleaving.

\begin{figure}[t]
\centering
\begin{tikzpicture}[font=\small]
  \draw[gadget,draw=framecol,fill=framecol!7] (-1.9,-0.6) rectangle (8.1,3.45);
  \node[anchor=north west,font=\small\bfseries,text=framecol] at (-1.8,3.38)
    {\(\gFrame(\app_1,\app_0)\)};
  \draw[line width=6pt,draw=framecol!40,line cap=round,line join=round]
    (0,0) -- (3.4,0) -- (3.4,1.3) -- (3.4,2.6) -- (6.2,2.6);
  \node[gloc] (g00) at (0,0) {\((0,0)\)};
  \node[gloc] (g10) at (3.4,0) {\((1,0)\)};
  \node[gloc] (g01) at (0,1.3) {\((0,1)\)};
  \node[gloc] (g11) at (3.4,1.3) {\((1,1)\)};
  \node[gloc] (g02) at (0,2.6) {\((0,2)\)};
  \node[gloc] (g12) at (3.4,2.6) {\((1,2)\)};
  \node[gloc] (out) at (6.2,2.6) {exit};
  \draw[edge] (-1.5,0) -- node[lab,above]{entry} (g00);
  \draw[xedge] (g00) -- node[lab,below,text=xcol]{\(\meet_x\)} (g10);
  \draw[xedge] (g01) -- node[lab,above,text=xcol]{\(\meet_x\)} (g11);
  \draw[xedge] (g02) -- node[lab,above,text=xcol]{\(\meet_x\)} (g12);
  \draw[yedge] (g00) -- node[lab,left,text=ycol]{\(\wrap_y\)} (g01);
  \draw[yedge] (g01) -- node[lab,left,text=ycol]{\(\meet_y\)} (g02);
  \draw[yedge] (g10) -- node[lab,right,text=ycol]{\(\wrap_y\)} (g11);
  \draw[yedge] (g11) -- node[lab,right,text=ycol]{\(\meet_y\)} (g12);
  \draw[tickedge] (g12) -- node[lab,below=3pt,align=center,text=zcol]
    {tick\\\(z=1\), \(z:=0\)} (out);
  \node[font=\scriptsize,align=left,anchor=west] at (4.55,0.65)
    {\textcolor{xcol}{\(\meet_x\): \(z+x=1\), \(x:=0\)}\\
     \textcolor{ycol}{\(\wrap_y\): \(y=1\), \(y:=0\)}\\
     \textcolor{ycol}{\(\meet_y\): \(z+y=1\), \(y:=0\)}};
  \node[font=\small] at (-2.2,3.2) {(a)};
\end{tikzpicture}

\bigskip
\begin{tikzpicture}[x=8.6cm,y=0.85cm,font=\small]
  \foreach \base/\lbl/\col in {0/y/ycol,1.7/x/xcol,3.4/z/zcol}{
    \draw[gray!45] (0,{\base+1}) -- (0,\base) -- (1.03,\base);
    \node[anchor=east,text=\col] at (-0.04,{\base+.5}) {\(\lbl\)};
    \node[anchor=east,font=\tiny] at (-0.006,\base) {\(0\)};
    \node[anchor=east,font=\tiny] at (-0.006,{\base+1}) {\(1\)};
  }
  \foreach \t in {.375,.6875,1}
    \draw[gray!45,densely dotted] (\t,-0.1) -- (\t,4.5);
  \begin{scope}[shift={(0,3.4)}]
    \draw[zcol,trace] (0,0) -- (1,1);
    \draw[zcol,drop] (1,1) -- (1,0);
    \node[anchor=south east,font=\scriptsize,text=zcol] at (0.995,1.0) {tick};
  \end{scope}
  \begin{scope}[shift={(0,1.7)}]
    \draw[xcol,trace] (0,.25) -- (.375,.625);
    \draw[xcol,drop] (.375,.625) -- (.375,0);
    \draw[xcol,trace] (.375,0) -- (1,.625);
    \filldraw[fill=white,draw=xcol,line width=.8pt] (.375,.625) circle (1.8pt);
    \node[anchor=south,font=\scriptsize,text=xcol] at (.375,.66) {\(\meet_x\)};
    \node[anchor=south west,font=\scriptsize,text=xcol] at (.008,.27) {\(\tfrac14\)};
    \node[anchor=west,font=\scriptsize,text=xcol] at (1.01,.625) {\(\tfrac58\)};
  \end{scope}
  \draw[ycol,trace] (0,.625) -- (.375,1);
  \draw[ycol,drop] (.375,1) -- (.375,0);
  \draw[ycol,trace] (.375,0) -- (.6875,.3125);
  \draw[ycol,drop] (.6875,.3125) -- (.6875,0);
  \draw[ycol,trace] (.6875,0) -- (1,.3125);
  \filldraw[fill=white,draw=ycol,line width=.8pt] (.375,1) circle (1.8pt);
  \filldraw[fill=white,draw=ycol,line width=.8pt] (.6875,.3125) circle (1.8pt);
  \node[anchor=south,font=\scriptsize,text=ycol] at (.375,1.02) {\(\wrap_y\)};
  \node[anchor=south,font=\scriptsize,text=ycol] at (.6875,.35) {\(\meet_y\)};
  \node[anchor=south west,font=\scriptsize,text=ycol] at (.008,.65) {\(\tfrac58\)};
  \node[anchor=west,font=\scriptsize,text=ycol] at (1.01,.3125) {\(\tfrac5{16}\)};
  \foreach \t/\l in {0/0,.375/\tfrac38,.6875/\tfrac{11}{16},1/1}
    \node[below,font=\scriptsize] at (\t,-0.1) {\(\l\)};
  \node[below,font=\scriptsize] at (.5,-0.55) {time \(z\) elapsed in the frame};
  \node[font=\small] at (-0.2,4.55) {(b)};
\end{tikzpicture}
\caption{(a)~The frame gadget \(\gFrame(\app_1,\app_0)\), used in the
first frame of \(\gTile(\tB)\). Moving right performs the next event on
\(x\) (blue), moving up the next event on \(y\) (orange); only the top
right corner has the tick. The shaded path is the run of
Example~\ref{ex:frame}. Since \(\meet_x\) and \(\wrap_y\) both occur
at time \(\frac38\), the path through \((0,1)\) works as well.
(b)~Clock values along that run. Solid lines rise at rate one; a dashed
drop is a reset, from an open circle to the axis.}
\label{fig:frame}
\end{figure}
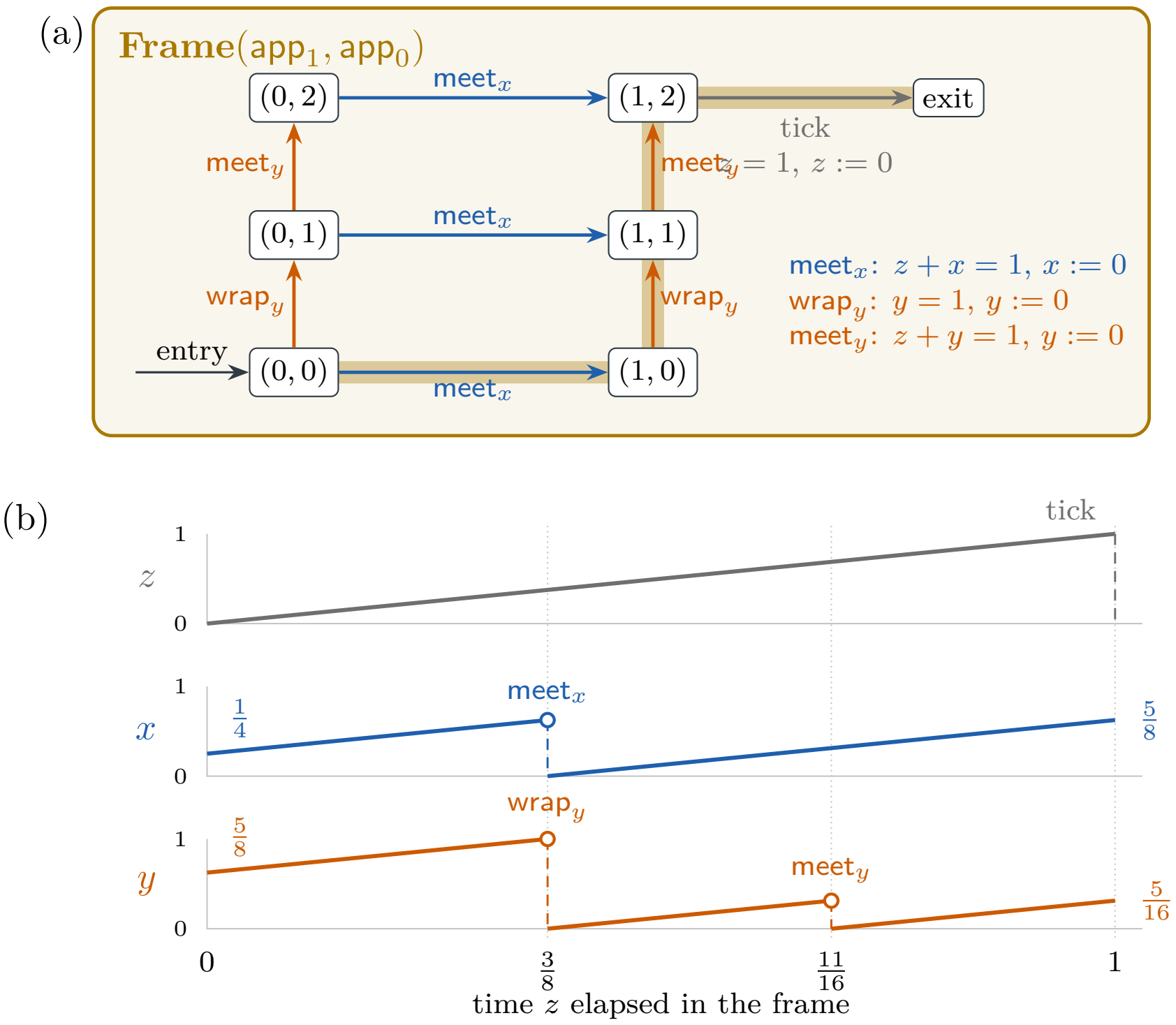

\begin{example}[a frame of the running example]\label{ex:frame}
Recall the tiles \(\tA=(\tw0,\bw{01})\) and \(\tB=(\tw{10},\bw0)\) of
Example~\ref{ex:running}. We look at the first frame of \(\tB\), which
is \(\gFrame(\app_1,\app_0)\): \(x\) appends \(\str1\) (the first bit of
\(\tw{10}\)) and \(y\) appends \(\str0\) (the only bit of \(\bw0\)). In
the run for the solution \(\tA\tB\), the frame is entered right after
\(\tA\), that is, with \(x=E(\tw0)=\frac14\) and
\(y=E(\bw{01})=\frac58\); Figure~\ref{fig:frame} shows the gadget and
the run. The meet of \(x\) happens at \(\frac{1-1/4}2=\frac38\), and
so does the wrap of \(y\), at \(1-\frac58=\frac38\). The meet of \(y\)
follows at \(1-\frac12\cdot\frac58=\frac{11}{16}\). At the tick,
\(x=1-\frac38=\frac58=E(\str{01})\) and
\(y=1-\frac{11}{16}=\frac5{16}=E(\str{010})\).
\end{example}
\begin{table}[t]
\centering
\caption{The tiles of the running example, frame by frame. A tile
\((u,v)\) takes \(m=\max\{1,|u|,|v|\}\) frames; in frame \(j\) the
command for \(x\) comes from the \(j\)-th bit of \(u\) (or \(\hold\) if
\(u\) has fewer than \(j\) bits), and likewise for \(y\) and \(v\).}
\label{tab:tiles}
\small
\renewcommand{\arraystretch}{1.3}
\begin{tabular}{@{}l l c l l l@{}}
\toprule
Tile & \((u,v)\) & \(m\) & Frame & Command on \(x\) & Command on \(y\)\\
\midrule
\(\tA\) & \((\tw0,\bw{01})\) & \(2\) & 1 & \(\app_0\) (bit \(\str0\) of \(u\)) & \(\app_0\) (bit \(\str0\) of \(v\))\\
        &                    &       & 2 & \(\hold\) (\(u\) has no 2nd bit) & \(\app_1\) (bit \(\str1\) of \(v\))\\
\addlinespace
\(\tB\) & \((\tw{10},\bw0)\) & \(2\) & 1 & \(\app_1\) (bit \(\str1\) of \(u\)) & \(\app_0\) (bit \(\str0\) of \(v\))\\
        &                    &       & 2 & \(\app_0\) (bit \(\str0\) of \(u\)) & \(\hold\) (\(v\) has no 2nd bit)\\
\bottomrule
\end{tabular}
\end{table}

\subsection{Whole tiles: the Tile Gadget}

\begin{definition}[tile gadget]
Let \((u,v)\) be a tile, let \(m=\max\{1,|u|,|v|\}\), and let
\((P_j,Q_j)\) be the commands of frame \(j\) of the tile, for
\(j=1,\dots,m\) (Section~\ref{sec:words}).

The gadget \(\gTile(u,v)\)
is the chain
\[
  \gFrame(P_1,Q_1)\ \longrightarrow\ \gFrame(P_2,Q_2)\ \longrightarrow\
  \cdots\ \longrightarrow\ \gFrame(P_m,Q_m),
\]
in which the exit of each frame gadget is the entry of the next one.
The entry of \(\gTile(u,v)\) is the entry of its first frame gadget, and
its exit is the exit of the last.
\end{definition}

\begin{lemma}[tile gadget]\label{lem:tile}
Let \(U\) and \(V\) be words over \(\{\str0,\str1\}\), and suppose that a
run enters \(\gTile(u,v)\) with values \(E(U),E(V)\). Let
\(m=\max\{1,|u|,|v|\}\) be the number of frames of the tile.
\begin{enumerate}[label=(\alph*),nosep]
\item (Exactness.) If the run reaches the exit, it does so \(m\) time
  units after entering, and then \(x=E(Uu)\), \(y=E(Vv)\) and \(z=0\).
\item (Existence.) The run can be continued so that it reaches the exit.
\end{enumerate}
\end{lemma}

\begin{proof}
For \(0\le j\le m\), let \(U_j\) be \(U\) followed by the first
\(\min\{j,|u|\}\) bits of \(u\), and define \(V_j\) from \(V\) and
\(v\) in the same way. We show by induction on \(j\) that every run
that gets through the first \(j\) frame gadgets leaves the \(j\)-th one
with \(x=E(U_j)\), \(y=E(V_j)\) and \(z=0\), after \(j\) time units,
and that some run does get through. For \(j=0\) this is the
assumption.

For the step, consider frame \(j+1\), and let
\((P_{j+1},Q_{j+1})\) be its commands. By Lemma~\ref{lem:enc}, the
entering values \(E(U_j)\) and \(E(V_j)\) lie in \((0,1)\), so
Lemma~\ref{lem:frame} applies to this frame. 
If \(u\) has a \((j+1)\)-th bit \(b\), then \(P_{j+1}=\app_b\) and
\(U_{j+1}=U_jb\), so
\(P_{j+1}(E(U_j))=\app_b(E(U_j))=E(U_jb)=E(U_{j+1})\), by the
definition of \(E\). If not,
then \(P_{j+1}=\hold\) and \(U_{j+1}=U_j\). The same holds for \(y\).
By Lemma~\ref{lem:frame}(a), every run that completes frame \(j+1\)
leaves it with the claimed values, one time unit later, and by
Lemma~\ref{lem:frame}(b) some run completes it. Finally
\(U_m=Uu\) and \(V_m=Vv\), because \(m\ge|u|\) and \(m\ge|v|\).
\end{proof}

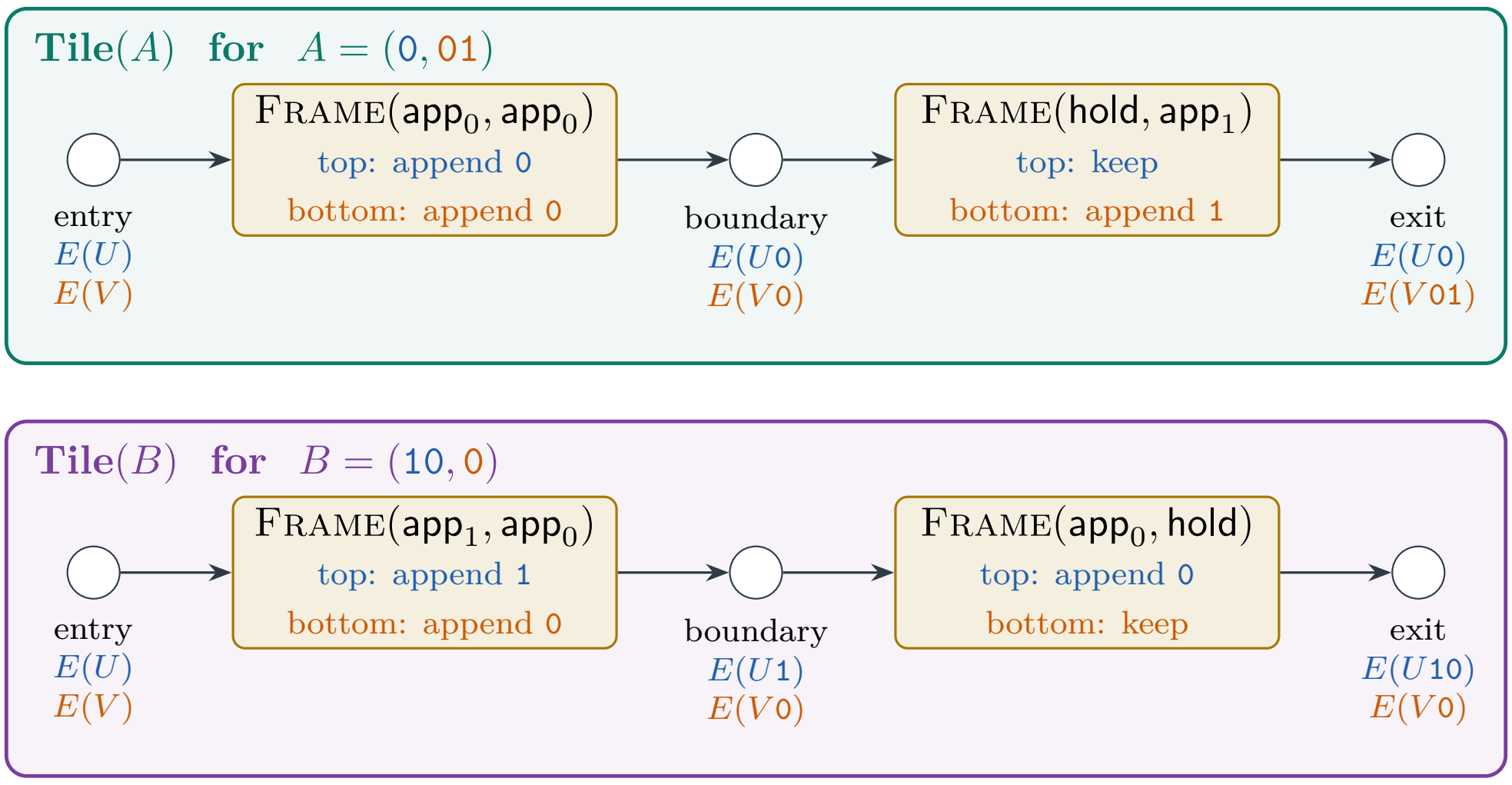
\begin{figure}[tb]
\centering
\begin{tikzpicture}[font=\small,
    fbox/.style={rounded corners=3pt,draw=framecol,fill=framecol!12,
                 line width=.6pt,minimum width=3.3cm,minimum height=1.2cm,
                 align=center,inner sep=2pt},
    port/.style={circle,draw=ink,fill=white,minimum size=4.5mm,inner sep=0pt}]
  \draw[gadget,draw=tileA,fill=tileA!6] (-0.75,-1.75) rectangle (12.15,1.3);
  \node[anchor=north west,font=\small\bfseries,text=tileA] at (-0.65,1.25)
    {\(\gTile(\tA)\) \ for \ \(\tA=(\tw0,\bw{01})\)};
  \node[port] (a0) at (0,0) {};
  \node[fbox] (fa1) at (2.85,0) {\(\gFrame(\app_0,\app_0)\)\\
     \scriptsize\textcolor{xcol}{top: append \(\str0\)}\\
     \scriptsize\textcolor{ycol}{bottom: append \(\str0\)}};
  \node[port] (a1) at (5.7,0) {};
  \node[fbox] (fa2) at (8.55,0) {\(\gFrame(\hold,\app_1)\)\\
     \scriptsize\textcolor{xcol}{top: keep}\\
     \scriptsize\textcolor{ycol}{bottom: append \(\str1\)}};
  \node[port] (a2) at (11.4,0) {};
  \draw[edge] (a0) -- (fa1);
  \draw[edge] (fa1) -- (a1);
  \draw[edge] (a1) -- (fa2);
  \draw[edge] (fa2) -- (a2);
  \node[lab,below=3pt of a0,align=center] {entry\\\textcolor{xcol}{\(E(U)\)}\\
    \textcolor{ycol}{\(E(V)\)}};
  \node[lab,below=3pt of a1,align=center] {boundary\\\textcolor{xcol}{\(E(U\str0)\)}\\
    \textcolor{ycol}{\(E(V\str0)\)}};
  \node[lab,below=3pt of a2,align=center] {exit\\\textcolor{xcol}{\(E(U\str0)\)}\\
    \textcolor{ycol}{\(E(V\str{01})\)}};
  \begin{scope}[yshift=-3.55cm]
  \draw[gadget,draw=tileB,fill=tileB!6] (-0.75,-1.75) rectangle (12.15,1.3);
  \node[anchor=north west,font=\small\bfseries,text=tileB] at (-0.65,1.25)
    {\(\gTile(\tB)\) \ for \ \(\tB=(\tw{10},\bw0)\)};
  \node[port] (b0) at (0,0) {};
  \node[fbox] (fb1) at (2.85,0) {\(\gFrame(\app_1,\app_0)\)\\
     \scriptsize\textcolor{xcol}{top: append \(\str1\)}\\
     \scriptsize\textcolor{ycol}{bottom: append \(\str0\)}};
  \node[port] (b1) at (5.7,0) {};
  \node[fbox] (fb2) at (8.55,0) {\(\gFrame(\app_0,\hold)\)\\
     \scriptsize\textcolor{xcol}{top: append \(\str0\)}\\
     \scriptsize\textcolor{ycol}{bottom: keep}};
  \node[port] (b2) at (11.4,0) {};
  \draw[edge] (b0) -- (fb1);
  \draw[edge] (fb1) -- (b1);
  \draw[edge] (b1) -- (fb2);
  \draw[edge] (fb2) -- (b2);
  \node[lab,below=3pt of b0,align=center] {entry\\\textcolor{xcol}{\(E(U)\)}\\
    \textcolor{ycol}{\(E(V)\)}};
  \node[lab,below=3pt of b1,align=center] {boundary\\\textcolor{xcol}{\(E(U\str1)\)}\\
    \textcolor{ycol}{\(E(V\str0)\)}};
  \node[lab,below=3pt of b2,align=center] {exit\\\textcolor{xcol}{\(E(U\str{10})\)}\\
    \textcolor{ycol}{\(E(V\str0)\)}};
  \end{scope}
\end{tikzpicture}
\caption{The tile gadgets for the tiles \(\tA\) and \(\tB\) of
Example~\ref{ex:running}. Each yellow box is a frame gadget, a grid as
in Figure~\ref{fig:frame}(a), and lasts one time unit. Below each circle
are the values stored there when the gadget is entered with values
\(E(U),E(V)\), for  words \(U\) and \(V\)
 over $\{\str0, \str1\}$ (Lemma~\ref{lem:tile}): the tile appends its top word to the word
stored in \(x\) and its bottom word to the word stored in \(y\). The
shorter word is padded by holds.}
\label{fig:tiles}
\end{figure}

\subsection{Starting and finishing: the initialization and check gadgets}

The \emph{initialization gadget} \(\gInit\) consists of two edges,
\[
  p_0\xrightarrow{\;z+x=1;\ \{x,y\}\;}h
  \xrightarrow{\;z=1;\ \{z\}\;}\qe ,
\]
where \(p_0\) is the initial location of the automaton. It stores the
empty word in both word clocks without using any fractional constant.

\begin{lemma}[initialization]\label{lem:init}
Every run of the automaton that leaves \(h\) begins with the two edges
of \(\gInit\), taken at times \(\frac12\) and \(1\). It enters \(\qe\)
with values \(\frac12,\frac12\), that is, with \(x=E(\varepsilon)\),
\(y=E(\varepsilon)\) and \(z=0\).
\end{lemma}

\begin{proof}
In \(p_0\) all clocks equal the elapsed time \(t\), so the guard
\(z+x=1\) forces \(t=\frac12\). Afterwards \(x=y=0\) and
\(z=\frac12\). The only edge leaving \(h\) requires \(z=1\), that is,
another \(\frac12\) time unit, after which \(x=y=\frac12\); then \(z\)
is reset.
\end{proof}

The \emph{check gadget} \(\gCheck\) is a single edge
\(\qp\xrightarrow{\;x=1\,\wedge\,y=1;\ \emptyset\;}f\) to the final
location \(f\). It compares the two word clocks without any difference
guard: two clocks that rise at the same rate reach \(1\) at the same
moment exactly when they are equal.

\begin{lemma}[check]\label{lem:check}
Suppose a run is in \(\qp\) with \(x=r\) and \(y=s\), where
\(r,s\in[0,1]\). The check edge can be taken after some delay if and
only if \(r=s\).
\end{lemma}

\begin{proof}
After a delay \(d\) the guard says \(r+d=1\) and \(s+d=1\), which
implies \(r=s\). Conversely, if \(r=s\) the delay \(d=1-r\ge0\) works.
\end{proof}

\begin{figure}[tb]
\centering
\begin{tikzpicture}[font=\small]
  \begin{scope}
    \draw[gadget,draw=initcol,fill=initcol!8] (-0.55,2.45) rectangle (4.85,4.3);
    \node[anchor=north west,font=\small\bfseries,text=initcol] at (-0.45,4.25)
      {\gInit};
    \node[loc] (p0) at (0,3.05) {\(p_0\)};
    \node[loc] (h) at (2.55,3.05) {\(h\)};
    \node[loc,fill=ink!6] (q0) at (5.55,3.05) {\(\qe\)};
    \draw[edge] (p0) -- node[lab,above]{\(z+x=1\)} node[lab,below]{\(x,y:=0\)} (h);
    \draw[edge] (h) -- node[lab,above]{\(z=1\)} node[lab,below]{\(z:=0\)} (q0);
    \begin{scope}[x=5.4cm,y=1.6cm]
      \draw[gray!50] (0,1.05) -- (0,0) -- (1.04,0);
      \node[font=\tiny,anchor=east] at (0,1) {\(1\)};
      \node[font=\tiny,anchor=east] at (0,0) {\(0\)};
      \draw[zcol,trace] (0,0) -- (1,1);
      \draw[zcol,drop] (1,1) -- (1,0);
      \draw[xcol,trace] (0,0) -- (.5,.5);
      \draw[ycol,trace,dashed] (0,0) -- (.5,.5);
      \draw[xcol,drop] (.5,.5) -- (.5,0);
      \draw[xcol,trace] (.5,0) -- (1,.5);
      \draw[ycol,trace,dashed] (.5,0) -- (1,.5);
      \node[font=\scriptsize,text=zcol,anchor=south east] at (1,1) {\(z\)};
      \node[font=\scriptsize,anchor=west] at (1.01,.5)
        {\textcolor{xcol}{\(x\)}\(=\)\textcolor{ycol}{\(y\)}\(=\tfrac12\)};
      \node[font=\tiny,anchor=north] at (.5,0) {\(\tfrac12\)};
      \node[font=\tiny,anchor=north] at (1,0) {\(1\)};
    \end{scope}
    \node[font=\small] at (-0.85,4.2) {(a)};
  \end{scope}
  \begin{scope}[xshift=7.75cm]
    \draw[gadget,draw=checkcol,fill=checkcol!8] (0.55,2.45) rectangle (5.45,4.3);
    \node[anchor=north west,font=\small\bfseries,text=checkcol] at (0.65,4.25)
      {\gCheck};
    \node[loc,fill=ink!6] (qp) at (0,3.05) {\(\qp\)};
    \node[loc,double] (f) at (4.8,3.05) {\(f\)};
    \draw[edge] (qp) -- node[lab,above]{\(x=1\wedge y=1\)}
      node[lab,below]{no reset} (f);
    \begin{scope}[x=5.4cm,y=1.6cm]
      \draw[gray!50] (0,1.05) -- (0,0) -- (1.04,0);
      \draw[gray!50,densely dotted] (0,1) -- (1.02,1);
      \node[font=\tiny,anchor=east] at (0,1) {\(1\)};
      \node[font=\tiny,anchor=east] at (0,0) {\(0\)};
      \draw[xcol!40,trace] (0,.25) -- (.75,1);
      \draw[ycol!40,trace] (0,.625) -- (.375,1);
      \node[font=\tiny,text=gray] at (.375,1.09) {\(\times\)};
      \node[font=\tiny,text=gray] at (.75,1.09) {\(\times\)};
      \draw[xcol,trace] (0,.3125) -- (.6875,1);
      \draw[ycol,trace,dashed] (0,.3125) -- (.6875,1);
      \filldraw[fill=checkcol,draw=white] (.6875,1) circle (2.2pt);
      \node[font=\tiny,anchor=north] at (.6875,0) {\(\tfrac{11}{16}\)};
      \node[font=\scriptsize,anchor=west,align=left] at (.75,.42)
        {after \(\tA\tB\): \(x=y=\tfrac5{16}\)\\
         \textcolor{gray}{after \(\tA\): \(\tfrac14\neq\tfrac58\)}};
      \node[font=\tiny,anchor=north] at (1,0) {delay};
    \end{scope}
    \node[font=\small] at (-0.85,4.2) {(b)};
  \end{scope}
\end{tikzpicture}
\caption{(a)~The initialization gadget and the clock values during it:
\(x\) and \(y\) coincide, are reset when \(z+x=1\), at time \(\frac12\),
and store \(\frac12=E(\varepsilon)\) when \(z\) is reset at time
\(1\). (b)~The check gadget. Word clocks with equal values reach \(1\) together
(green dot); after \(\tA\tB\) this happens after a delay of
\(\frac{11}{16}\). Unequal values, as after \(\tA\) alone, reach \(1\)
at different moments, so the guard never holds.}
\label{fig:initcheck}
\end{figure}
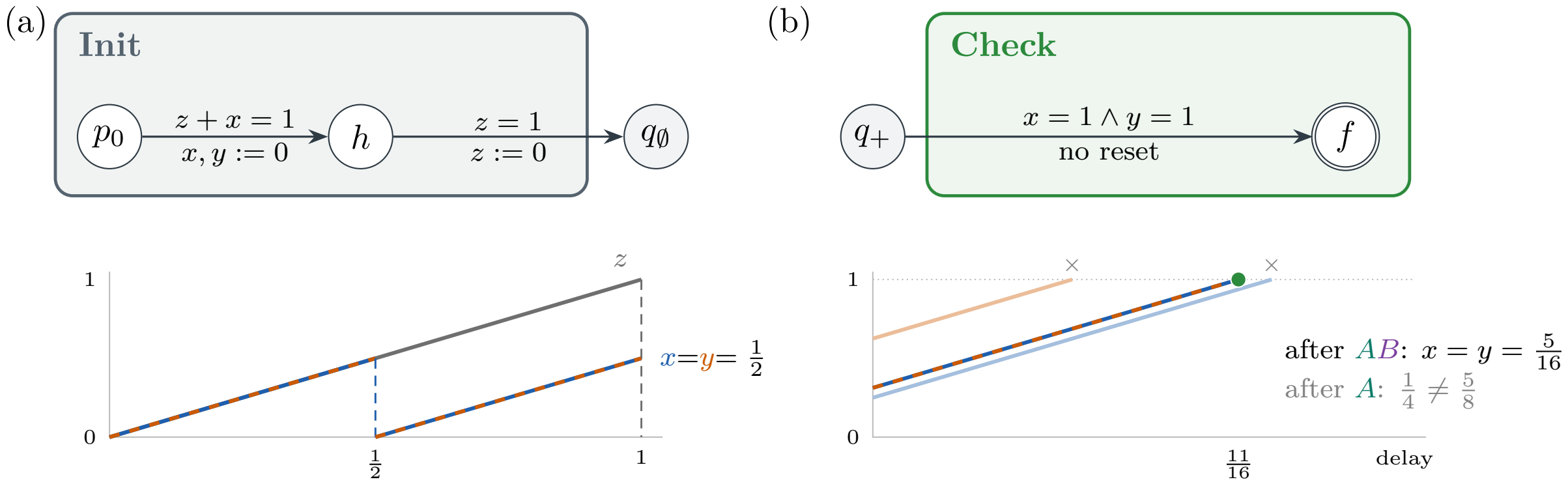
\FloatBarrier

\section{Putting Together : The automaton of a PCP instance}\label{sec:assembly}

Let \(I\) be a PCP  instance with tiles \((u_1,v_1),\dots,(u_n,v_n)\). The timed 
automaton \(\Aut_I\) is assembled from the gadgets as follows.
\begin{itemize}[nosep]
\item The initialization gadget leads from the initial location \(p_0\)
  to the location  \(\qe\).
\item For every tile \(i\) and each ``hub'' \(q\in\{\qe,\qp\}\), there is a
  copy of \(\gTile(u_i,v_i)\) whose entry is \(q\) and whose exit is
  \(\qp\). All other locations of the copy are new.
\item The check gadget leads from \(\qp\) to \(f\), the only final
  location.
\end{itemize}
All edges carry the same letter.

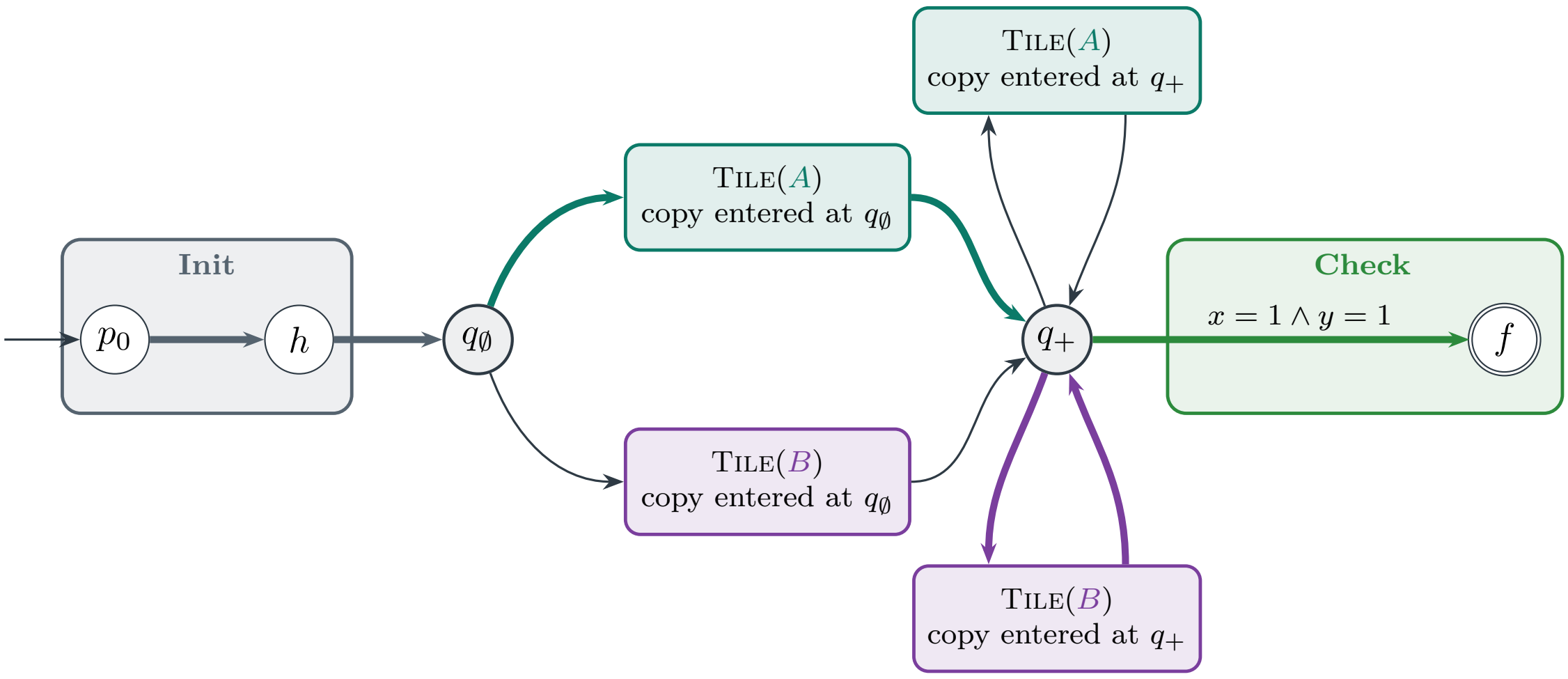
\begin{figure}[t]
\centering
\begin{tikzpicture}[font=\small,
    tbox/.style={rounded corners=4pt,line width=.9pt,minimum width=2.7cm,
                 minimum height=1cm,align=center,font=\scriptsize},
    hub/.style={loc,fill=ink!8,line width=.8pt},
    run/.style={line width=1.9pt}]
  \draw[gadget,draw=initcol,fill=initcol!10] (-0.5,-0.7) rectangle (2.25,0.95);
  \node[font=\scriptsize\bfseries,text=initcol] at (0.875,0.72) {\gInit};
  \draw[gadget,draw=checkcol,fill=checkcol!10] (10.0,-0.7) rectangle (13.75,0.95);
  \node[font=\scriptsize\bfseries,text=checkcol] at (11.85,0.72) {\gCheck};
  \node[loc] (p0) at (0,0) {\(p_0\)};
  \node[loc] (h) at (1.75,0) {\(h\)};
  \node[hub] (q0) at (3.45,0) {\(\qe\)};
  \node[hub] (qp) at (8.95,0) {\(\qp\)};
  \node[loc,double] (f) at (13.2,0) {\(f\)};
  \node[tbox,draw=tileA,fill=tileA!12] (A1) at (6.2,1.35)
    {\gTile\((\tA)\)\\copy entered at \(\qe\)};
  \node[tbox,draw=tileB,fill=tileB!12] (B1) at (6.2,-1.35)
    {\gTile\((\tB)\)\\copy entered at \(\qe\)};
  \node[tbox,draw=tileA,fill=tileA!12] (A2) at (8.95,2.65)
    {\gTile\((\tA)\)\\copy entered at \(\qp\)};
  \node[tbox,draw=tileB,fill=tileB!12] (B2) at (8.95,-2.65)
    {\gTile\((\tB)\)\\copy entered at \(\qp\)};
  \draw[edge] (-1.05,0) -- (p0);
  \draw[edge,run,draw=initcol] (p0) -- (h);
  \draw[edge,run,draw=initcol] (h) -- (q0);
  \draw[edge,run,draw=tileA] (q0) to[out=70,in=180] (A1.west);
  \draw[edge,run,draw=tileA] (A1.east) to[out=0,in=150] (qp);
  \draw[edge] (q0) to[out=-70,in=180] (B1.west);
  \draw[edge] (B1.east) to[out=0,in=-150] (qp);
  \draw[edge] (qp.110) to[out=110,in=-90] ($(A2.south)+(-0.65,0)$);
  \draw[edge] ($(A2.south)+(0.65,0)$) to[out=-90,in=70] (qp.70);
  \draw[edge,run,draw=tileB] (qp.-110) to[out=-110,in=90] ($(B2.north)+(-0.65,0)$);
  \draw[edge,run,draw=tileB] ($(B2.north)+(0.65,0)$) to[out=90,in=-70] (qp.-70);
  \draw[edge,run,draw=checkcol] (qp) -- node[lab,above,pos=.55]{\(x=1\wedge y=1\)} (f);
\end{tikzpicture}
\caption{The automaton \(\Aut_I\) for the instance of
Example~\ref{ex:running}, with every gadget drawn as a box; their
contents are shown in Figures~\ref{fig:frame}(a), \ref{fig:tiles}
and~\ref{fig:initcheck}. Every tile
gadget has two copies with their own internal locations: one entered at
\(\qe\) for the first tile and one entered at \(\qp\) for every later
tile. Only \(\qp\) has the check edge. The thick edges show the
accepting run of Figure~\ref{fig:overview}: \gInit, the copy of
\(\gTile(\tA)\) entered at \(\qe\), the copy of \(\gTile(\tB)\) entered
at \(\qp\), and \gCheck.}
\label{fig:automaton}
\end{figure}

Figure~\ref{fig:automaton} shows \(\Aut_I\) for the instance of
Example~\ref{ex:running}, with every gadget drawn as a box. The
complete automaton is obtained by filling in the boxes with the gadgets
drawn earlier: \gInit\ and \gCheck\ are shown in
Figure~\ref{fig:initcheck}(a) and~(b), both tile gadgets in
Figure~\ref{fig:tiles}, and each yellow frame gadget of
Figure~\ref{fig:tiles} is a grid like the one drawn for
\(\gFrame(\app_1,\app_0)\) in Figure~\ref{fig:frame}(a).

The two hubs serve different purposes. At \(\qe\) both stored words are
empty and therefore equal. A check edge leaving \(\qe\) would accept
every instance, although a solution must be nonempty. The check
therefore leaves only \(\qp\), and \(\qp\) can be entered only through
the exit of a tile gadget, so at least one tile has been completed
whenever the check is taken. Each tile may be the first tile of a
solution, entered from \(\qe\), or a later one, entered from \(\qp\).
This is why every tile gadget appears twice. Since the copies have new
internal locations, every location other than the hubs belongs to
exactly one gadget, which makes the shape of runs easy to describe
(Lemma~\ref{lem:shape}).

Consider a frame gadget \(\gFrame(P,Q)\) with \(\ev(P)\) of length \(k\)
and \(\ev(Q)\) of length \(\ell\), where \(k,\ell\le2\). It has
\((k+1)(\ell+1)\le9\) grid locations. From each location \((i,j)\)
there is an edge for the next event on \(x\) if \(i<k\), and one for the
next event on \(y\) if \(j<\ell\), which gives
\(k(\ell+1)+\ell(k+1)\le12\) event edges. In addition there is one tick
edge, from \((k,\ell)\) to the exit.

A copy of \(\gTile(u_i,v_i)\) is a chain of \(m_i=\max\{1,|u_i|,|v_i|\}\)
frame gadgets, in which the exit of each frame gadget is the entry of the
next one. The entry of the first frame gadget is a hub, and the exit of
the last one is \(\qp\). So a copy contributes at most \(9m_i\) locations
other than the hubs: nine grid locations per frame gadget, where the
exit of a frame gadget is counted as the entry of the next one. Each
tile has two copies, so the tiles contribute at most
\(18\sum_i m_i\) locations. The initialization and check gadgets add
the locations \(p_0\), \(h\), \(\qe\), \(\qp\) and \(f\), which gives at
most
\[
  5+18\sum_i\max\{1,|u_i|,|v_i|\}
\]
locations. The number of edges is bounded in the same way, by
\(26\sum_i m_i+3\): at most thirteen per frame gadget, two copies per
tile, and the three edges of \(\gInit\) and \(\gCheck\).

The automaton \(\Aut_I\) is computed from \(I\) by going through the
tiles. For each tile \((u_i,v_i)\) and each hub, the algorithm writes
down \(m_i\) frame gadgets. For frame \(j\), the commands \(P_j,Q_j\)
are read off from the \(j\)-th bits of \(u_i\) and \(v_i\), as in
Section~\ref{sec:words}, and the grid is built from \(\ev(P_j)\) and
\(\ev(Q_j)\) by Definition~\ref{def:frame}. The running time is
linear in the size of the instance, up to a constant factor.

\subsection{Correctness}\label{sec:proof}

\begin{lemma}[shape of accepting runs]\label{lem:shape}
Every run of \(\Aut_I\) that reaches \(f\) consists of the two moves of
\(\gInit\), then complete traversals of copies of tile gadgets for tiles
\(i_1,\dots,i_k\) with \(k\ge1\), and finally the move of \(\gCheck\).
The first of these copies is entered at \(\qe\) and the others at
\(\qp\); each copy is entered at the moment when the previous part of
the run ends, and then \(z=0\).
\end{lemma}

\begin{proof}
Follow the locations visited by the run. The only edges leaving \(p_0\)
and \(h\) are those of \(\gInit\). The edges leaving \(\qe\) are the
first edges of the copies entered at \(\qe\). Every edge leaving a
location inside a copy belongs to that copy, and the copy can be left
only through its exit \(\qp\). Inside a copy the run passes through the
frame gadgets in order and leaves each of them by its tick. The edges
leaving \(\qp\) are the first edges of the copies entered at \(\qp\) and
the check edge, and no edge leaves \(f\). So a run that ends in \(f\)
decomposes as claimed. We have \(k\ge1\) because the check edge leaves
\(\qp\), which can only be entered through the exit of a copy. Every
copy is entered at a hub that the run has just reached through the
reset of \(z\) at the end of \(\gInit\) or through a tick, so \(z=0\)
at that moment.
\end{proof}

\begin{proof}[Proof of Theorem~\ref{thm:main}]
Let \(I\) be an instance of binary PCP. We show that the language of
\(\Aut_I\) is nonempty if and only if \(I\) has a solution.

\emph{An accepting run yields a solution.} Consider a run that reaches
\(f\), with tiles \(i_1,\dots,i_k\) as in Lemma~\ref{lem:shape}, and let
\(J=i_1\cdots i_k\). By Lemma~\ref{lem:init}, the run enters \(\qe\)
with values \(E(\varepsilon),E(\varepsilon)\). Applying
Lemma~\ref{lem:tile}(a) to the successive copies, it enters \(\qp\)
after the \(j\)-th tile with values
\(E(u_{i_1}\cdots u_{i_j}),E(v_{i_1}\cdots v_{i_j})\). After the last
tile it is in \(\qp\) with
\(x=E(u_J)\) and \(y=E(v_J)\), and it takes the check edge after some
delay. By Lemma~\ref{lem:enc} both values lie in
\((0,1)\), so by Lemma~\ref{lem:check} they are equal, and by
Lemma~\ref{lem:enc} again \(u_J=v_J\). Since \(k\ge1\), the sequence
\(J\) is a solution.

\emph{A solution yields an accepting run.} Let \(J=i_1\cdots i_k\) be a
solution. By Lemma~\ref{lem:init}, a run reaches \(\qe\) with values
\(E(\varepsilon),E(\varepsilon)\). By Lemma~\ref{lem:tile}, it can
traverse the copy of \(\gTile(u_{i_1},v_{i_1})\) entered at \(\qe\) and
then the copies of \(\gTile(u_{i_j},v_{i_j})\) entered at \(\qp\), for
\(j=2,\dots,k\). It arrives at \(\qp\) with \(x=E(u_J)\) and
\(y=E(v_J)\). These values are equal because \(u_J=v_J\), so by
Lemma~\ref{lem:check} the run can take the check edge and reach \(f\).

\emph{The reduction.} The automaton \(\Aut_I\) is computable from \(I\)
and lies in the class of Theorem~\ref{thm:main}. It has three clocks
and one letter, and all its updates are resets to zero. Its guards are
\(x=1\), \(y=1\), \(z+x=1\) and \(z+y=1\) for the events, \(z=1\) for
the ticks and the second edge of \(\gInit\), \(z+x=1\) for the first
edge of \(\gInit\), and \(x=1\wedge y=1\) for the check. If emptiness
were decidable for this class, testing whether the language of
\(\Aut_I\) is empty would decide whether \(I\) has a solution. This
contradicts Post's theorem, which holds for binary instances
(Section~\ref{sec:words}).
\end{proof}

The run in Figure~\ref{fig:overview} is the run built in the second
part of the proof for the solution \(\tA\tB\) of
Example~\ref{ex:running}. The initialization takes the first time unit,
the tile \(\tA\) the next two, and the tile \(\tB\) the two after that.
At time \(3\), when \(\tA\) has been processed, the run is in \(\qp\)
with \(x=\frac14=E(\tw0)\) and \(y=\frac58=E(\bw{01})\). The check
cannot be taken there, because \(x\) would reach \(1\) after
\(\frac34\) time units and \(y\) after \(\frac38\);
Figure~\ref{fig:initcheck}(b) shows this situation. At time \(5\), when
\(\tA\tB\) has been processed, the run is in \(\qp\) again, now with
\(x=y=\frac5{16}=E(\str{010})\), and it takes the check edge
\(\frac{11}{16}\) time units later, at time \(\frac{91}{16}\).

\begin{corollary}\label{cor:threshold}
Three is the least number of clocks for which emptiness of timed
automata with additive clock constraints is undecidable.
\end{corollary}

\begin{proof}
Theorem~\ref{thm:main} gives undecidability for three clocks. For two
clocks, B\'erard and Dufourd~\cite[Proposition~1]{BD} show that
emptiness is decidable even with all atoms \(c\bowtie n\),
\(c-d\bowtie n\) and \(c+d\bowtie n\). An automaton with fewer clocks
can be regarded as a two-clock automaton with an unused clock.
\end{proof}

\section{Why three clocks suffice}\label{sec:why}

With the whole construction in view, we can say what makes three
clocks enough; by Corollary~\ref{cor:threshold}, two clocks are not.

The three clocks have separate roles. The frame clock \(z\) only
measures time within a frame. It is zero at every boundary, so it
carries no information from one frame to the next. Each word clock
carries one of the two words from frame to frame, and nothing else.
Three features of the construction make this division of labour
possible.

\emph{A value is written by timing a reset.} A word clock that is last
reset at time \(t\) of a frame shows \(1-t\) when the frame ends. So a
word clock is written by resetting it at the right moment, and no other
clock has to remember the value in the meantime
(Section~\ref{sec:gadgets} and Figure~\ref{fig:commands}).

\emph{One frame clock serves two word clocks.} What a frame does to a
word clock is determined by its offset \(c-z\), which neither waiting
nor the events on the other word clock change. Both word clocks can
therefore be updated in the same frame, whatever the order of their
events, and they share the single frame clock
(Lemmas~\ref{lem:offset} and~\ref{lem:frame}).

\emph{Equality is tested by a common deadline.} Two word clocks reach
\(1\) at the same moment exactly when they hold the same value, so the
guard \(x=1\wedge y=1\) tests equality without any further clock and
without a difference constraint (Lemma~\ref{lem:check}).

These features also explain the choice of PCP: a solution is verified
by appending bits and comparing once at the end, and both operations
are available with three clocks. In the four-clock construction of
B\'erard and Dufourd~\cite{BD}, by contrast, a counter value is the
number of events in an interval and three further clocks exchange roles
from one interval to the next. Here a whole word is the value of a single clock at a frame
boundary, and that clock carries it to the next frame on its own.

\section{Lean Formalization}

We prompted Claude to obtain a formalization of our undecidability
proof in Lean~4 with the Mathlib library; it is available at
\url{https://github.com/dionreji/three-o-clock}. The development
defines timed automata, timed words and acceptance as in
Section~\ref{sec:ta}, builds an automaton \(\Aut_I\) from \(I\)
following the construction of Section~\ref{sec:assembly}, and proves that the language of \(\Aut_I\)
is nonempty if and only if \(I\) has a solution, that \(\Aut_I\) lies in
the class of Theorem~\ref{thm:main}, and that \(I\mapsto\Aut_I\) is
primitive recursive. Post's theorem, the undecidability of PCP, is not part of Mathlib, so
the formal version of Theorem~\ref{thm:main} takes it as a hypothesis:
it states that if PCP is undecidable, then so is emptiness for the
class of Theorem~\ref{thm:main}. In the formalization, wrap and meet are called \(U\) and
\(S\), and the offset is called the drift.

\end{document}